\documentclass[pdflatex,sn-nature]{sn-jnl}
\usepackage{graphicx,amsmath,amssymb,textcomp,xcolor}
\usepackage{placeins}
\graphicspath{{figures/}}

\hypersetup{pdftitle={Which b-value estimator works best? A guide to incomplete and tapered seismic catalogues},
 pdfauthor={Emanuele Biondini, Davide Zaccagnino, Danijel Schorlemmer and Laura Gulia}}

\begin{document}

\title{Which b-value estimator works best?}
\subtitle{A guide to incomplete and tapered seismic catalogues}

\author*[1]{\fnm{Emanuele} \sur{Biondini}}\email{emanuele.biondini@unipi.it}
\author[2,3]{\fnm{Davide} \sur{Zaccagnino}}
\author[4,5]{\fnm{Danijel} \sur{Schorlemmer}}
\author[1]{\fnm{Laura} \sur{Gulia}}

\affil[1]{\orgdiv{Department of Earth Sciences}, \orgname{University of Pisa}, \orgaddress{\city{Pisa}, \country{Italy}}}
\affil[2]{\orgdiv{Institute of Risk Analysis, Prediction and Management (Risks-X), Academy for Advanced Interdisciplinary Studies}, \orgname{Southern University of Science and Technology}, \orgaddress{\city{Shenzhen}, \country{China}}}
\affil[3]{\orgname{Istituto Nazionale di Geofisica e Vulcanologia}, \orgaddress{\city{Rome}, \country{Italy}}}
\affil[4]{\orgdiv{Swiss Seismological Service}, \orgname{ETH Zürich}, \orgaddress{\city{Zürich}, \country{Switzerland}}}
\affil[5]{\orgname{GFZ Helmholtz Centre for Geosciences}, \orgaddress{\city{Potsdam}, \country{Germany}}}

\abstract{The slope of the Gutenberg-Richter law, referred to as the b-value, is central to earthquake forecasting and fault mechanics. Works on its estimation have focused mostly on catalogue incompleteness, but little is known about how estimators behave when the magnitude distribution tapers above a corner magnitude, a condition detected in induced seismicity and during some sequences. Here, we compare five estimators using simulated data where the b-value is known. In complete catalogues, b-positive and b-more-positive, designed for incompleteness, overestimate b more than Aki-Utsu. In incomplete catalogues, however, Aki-Utsu severely underestimates b-value, whereas b-positive and b-more-positive remain more robust. Fitting b and the corner magnitude together (b-tapered) removes the bias in complete catalogues. Adding a detection function (b-tapered incomplete, introduced here) extends this to incomplete catalogues, provided enough events sample both ends of the distribution, but it can underestimate the b-value when detection changes rapidly. Our results suggest that no universal estimator exists and its choice should be based on the completeness and tapering of the catalogue.}


\maketitle

\FloatBarrier
\section{Introduction}

Large earthquakes are much less frequent than smaller ones, with their sizes following a power-law distribution called Gutenberg-Richter law over a wide range of magnitudes~\cite{GutenbergRichter1944}.

In cumulative form, the Gutenberg-Richter law reads

\begin{equation}
\label{eq:main1}
\log N(\geq M) = a - bM
\end{equation}

where \(N( \geq M)\) is the number of earthquakes of magnitude \(M\) or larger and \(a\) measures the overall seismicity rate. The slope \(b\), the b-value, describes the ratio between the numbers of small and large earthquakes. The law holds only for magnitudes at which the catalogue is complete, that is, contains all the earthquakes that occurred.

When b-value is 1.0, the expected number of earthquakes with a magnitude equal to or larger than a given threshold is ten times the expected number of earthquakes with a magnitude equal to or greater than a threshold one magnitude unit higher. Therefore, for a fixed seismic rate of small events, a lower b-value implies a higher probability of potentially damaging earthquakes over the same temporal horizon. Time-dependent forecasts use the b-value to extrapolate the recurrence rate of earthquakes to a target magnitude~\cite{ReasenbergJones1989,WiemerEtAl2002,GerstenbergerEtAl2005,MizrahiEtAl2024}. Forecasting experiments have also tested whether changes in b-value during a sequence can help anticipate a larger shock~\cite{GuliaEtAl2016,GuliaWiemer2019,GuliaEtAl2024,BiondiniEtAl2025}.

The physical motivation for tracking the b-value originates largely from rock-fracture experiments. These observations showed that, as differential stress increases, larger fractures become more frequent relative to smaller ones~\cite{Scholz1968,Scholz2015}. On a heterogeneous fault, slip on one asperity may bring neighbouring asperities closer to failure, promoting stress concentration and increasing likelihood of large ruptures relative to smaller ones~\cite{ZaccagninoEtAl2022}. This relationship between stress and rupture size has motivated the interpretation of b-value variation in different faulting regimes~\cite{SchorlemmerEtAl2005,GuliaWiemer2010,PetruccelliEtAl2019,Zaccagnino2026} and has supported the use of the b-value as an indicator of fault stress.

One of the earliest examples of this application comes from Parkfield, where a local minimum in b-value was interpreted as indicating a highly stressed patch of the San Andreas fault~\cite{WiemerWyss1997,SchorlemmerEtAl2005}. These results suggested that temporal variation in the b-value could provide insight into changes in fault stress, for instance through comparison between periods before and after mainshocks, or between triggered and background seismicity~\cite{TormannEtAl2015,GuliaEtAl2018,StalloneMarzocchi2019}.

Early studies estimated the b-value by fitting a straight line to the frequency-size distribution of earthquake sizes on a semi-logarithmic scale. Aki~\cite{Aki1965} and Utsu~\cite{Utsu1965}, instead, derived the maximum-likelihood estimator from the average amount by which the magnitudes of the events exceed a lower threshold known as completeness magnitude (Mc), above which the catalogue is assumed to be complete. Missing events just above this threshold increase the average amount by which the recorded magnitudes exceed it and consequently lead to an underestimated b-value. Reliable b-value estimation therefore requires careful consideration of both magnitude rounding, which biases the estimate unless the bin width is considered~\cite{Bender1983}, and catalogue incompleteness. The latter is generally expressed in terms of Mc, above which the number of undetected seismic events becomes statistically negligible~\cite{WiemerWyss2000,WoessnerWiemer2005,SchorlemmerWoessner2008}.

The historical difficulty in monitoring the b-value in near-real time is that, immediately after a large earthquake, the signals of the mainshock and of the many aftershocks overlap and can obscure smaller aftershocks for hours to days~\cite{HelmstetterEtAl2006}, leaving the recorded sequence with a relative deficit of small events and resulting in a downward bias in the estimated b-value. When Mc changes rapidly, as commonly occurs during aftershock sequences, using positive magnitude differences relative to an earlier earthquake reduces the sensitivity of the b-value estimates to completeness. This approach led to the development of a new class of estimators known as b-positive estimators~\cite{vanderElst2021}. Among subsequent developments, the b-more-positive estimator provides improved statistical efficiency~\cite{LippielloPetrillo2024}. Once a magnitude exceeds a threshold above Mc, the distribution of the amount by which it exceeds the threshold is the same whatever threshold is chosen. This property explains why different selections of magnitudes or magnitude differences can be described by the same underlying statistical relationship~\cite{vanderElst2021,LippielloPetrillo2024,BiondiniEtAl2026}.

However, all these methods assume that earthquake magnitudes follow the Gutenberg-Richter law above the whole spectrum of values larger than Mc, extending indefinitely towards larger magnitudes. This assumption may not hold even when the catalogue is complete.

So far, research on b-value estimation has mainly focused on completeness as the primary requirement for obtaining reliable estimates. However, the finite dimensions of faults and the limited energy available for generating earthquakes impose an upper bound on rupture size~\cite{PachecoEtAl1992,SpassianiMarzocchi2021,BaraniEtAl2025}. This upper bound is often reflected in the frequency-magnitude distribution as a tapering of the upper tail of the Gutenberg-Richter law. The resulting deficit of large-magnitude events causes the distribution to bend downwards around a characteristic magnitude known as the corner magnitude, Mx~\cite{Kagan2002}. When Mx is close to Mc, the bend falls within the magnitude range used to estimate the b-value, leading to an upward bias when conventional estimation algorithms, such as Aki-Utsu, b-positive and b-more-positive, are applied. In this case, an untapered fit interprets the reduced number of large-magnitude events as a steeper slope, resulting in a higher b-value even though the slope of the underlying Gutenberg-Richter distribution remains unchanged (consistently with~\cite{Kagan2010,MarzocchiEtAl2020,GeffersEtAl2022}).

This ambiguity is particularly relevant when interpreting b-value maps in areas where only a limited number of earthquakes are available and the maximum observed magnitudes are relatively low, such as in seismic swarms or specific tectonic settings. For instance, in regions characterised by high heat flow, thin brittle layers may limit rupture dimensions. In such cases, a high fitted b-value could then reflect a low corner magnitude rather than a genuinely steeper underlying Gutenberg-Richter distribution.

Here, we systematically investigate how the available magnitude range between Mx and Mc controls the upward bias in the classical b-value estimates. To this end, we use simulated catalogues with a known b-value and consider different levels of completeness. We then vary Mx while keeping b-value fixed and compare the performances of Aki-Utsu, b-positive and b-more-positive estimators. We also consider two tapered Gutenberg-Richter-based estimators: b-tapered, which jointly estimates the b-value and corner magnitude, and b-tapered-incomplete, introduced here, which additionally accounts for catalogue incompleteness through a detection function~\cite{OgataKatsura1993}. Our results show that no single estimator consistently outperforms all others over the entire range of incompleteness and tapering conditions. Therefore, we argue that the choice of the b-value estimator should depend on the specific characteristics of the catalogue being analysed, such as its level of incompleteness, the number of events and how close the corner magnitude is to the lowest magnitude analysed.

\FloatBarrier
\section{The effect of the corner-magnitude}

Let \(x =  M -  M_{c}\), the number of magnitude units above the completeness magnitude \(M_{c}\). Under the Gutenberg-Richter law, the fraction of events with magnitudes equal or greater than \(M_{c} +  x\) is

\begin{equation}
\label{eq:main2}
S_{GR}(x) =  10^{- bx}
\end{equation}

Kagan's model accounts for the reduced occurrence of large earthquakes as their seismic moments approach the corner moment. Expressed in terms of the corner magnitude \(M_{x}\), the corresponding fraction becomes~\cite{KaganSchoenberg2001,Kagan2002}

\begin{equation}
\label{eq:main3}
S(x) =  10^{- bx} \exp \left\lbrack - \frac{10^{1.5x} -  1}{10^{1.5\left( M_{x} -  M_{c} \right)}} \right\rbrack
\end{equation}

The exponential term accounts for the reduction in frequency of large events relative to the Gutenberg-Richter distribution. As \(x\) increases, this reduction becomes progressively stronger. Its effect is more pronounced when the difference between \(M_{x}\) and \(M_{c}\) is smaller.

The b-value is commonly estimated using the Aki-Utsu maximum-likelihood estimator~\cite{Aki1965,Utsu1965}. For a catalogue complete above \(M_{c}\), the estimate depends only on the mean magnitude \(\left\langle M \right\rangle\) of the recorded events, apart from a half-bin correction for binned magnitudes~\cite{Utsu1965,Bender1983}:

\begin{equation}
\label{eq:main4}
b =  \frac{\log_{10}(e)}{\langle M\rangle -  M_{c}}
\end{equation}

According to Equation~\eqref{eq:main4}, the estimated b-value increases as the mean number of magnitude units above \(M_{c}\) decreases. For a sufficiently large catalogue, the mean number of magnitude units above~\(M_{c}\) can be expressed as the integral of the cumulative distribution~\(S(x)\)~over all values of \(x\). This follows from the statistical property that the mean of a non-negative variable equals the integral of its survival function. Substituting this expression into Equation~\eqref{eq:main4} gives the estimated slope \(b_{est}\)

\begin{equation}
\label{eq:main5}
b_{est} =  \frac{1}{\ln (10)\,\int_{0}^{\infty}{S(x)\, dx}}.
\end{equation}

\begin{figure}[!htbp]
  \centering
  \includegraphics[trim=20.9197bp 12.3915bp 11.1108bp 0bp,clip,width=0.84\linewidth,height=0.70\textheight,keepaspectratio]{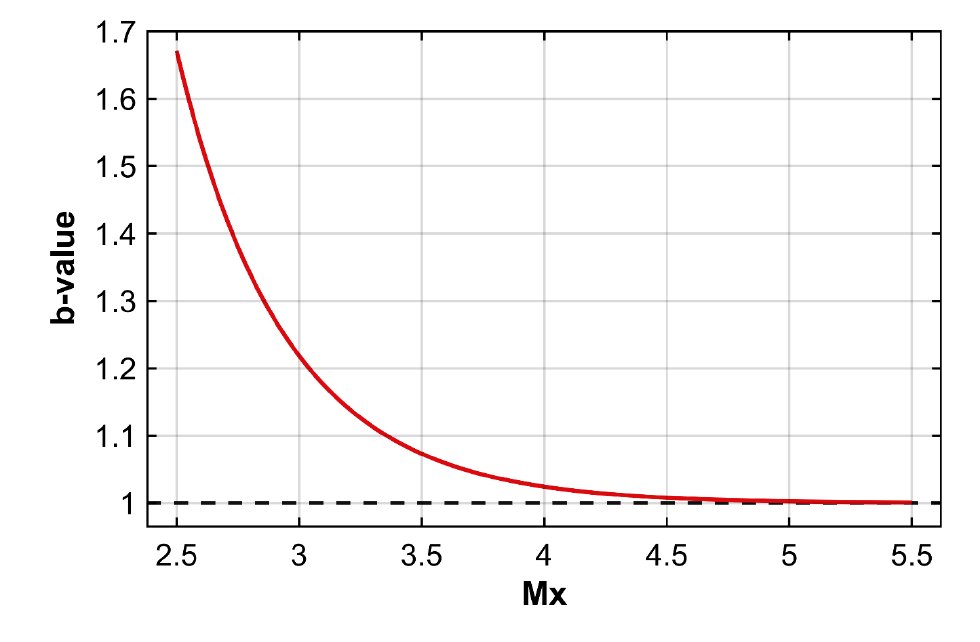}
  \caption[]{\textbf{Theoretical effect of corner magnitude on the fitted b-value for a complete catalogue with} \(\mathbf{M}_{\mathbf{c}}\mathbf{= 2.0}\)\textbf{.} The red curve shows the b-value obtained by fitting a Gutenberg-Richter distribution to a tapered magnitude distribution, as given by Equation~\eqref{eq:main5}, as a function of the corner magnitude \(M_{x}\). The dashed black line marks the true b-value = 1.0.}
  \label{fig:1}
\end{figure}

Since tapering reduces the area under the cumulative distribution (represented by the denominator), the resulting estimate \(b_{est}\) is higher than the true \(b\)-value. Figure~\ref{fig:1} illustrates this effect by showing \(b_{est}\) as a function of the corner magnitude for \(b =  1.0\) and \(M_{c} =  2.0\).

To further characterise the effect of tapering, let \(g(x)\) measure the local slope (derivative) of the cumulative frequency-magnitude distribution at \(M_{c} +  x\). Taking the negative derivative of the base-10 logarithm of Equation~\eqref{eq:main3} with respect to \(x\) gives

\begin{equation}
\label{eq:main6}
g(x) =  b +  1.5 \times  10^{1.5\left( M_{c} +  x -  M_{x} \right)}.
\end{equation}

This expression shows that the local slope increases with magnitude as the taper becomes progressively more pronounced and thus the b-value estimate is biased upward when standard methods are applied to calculate its value in the presence of a physical taper. At the corner magnitude, the exponent is identically zero and the local slope becomes \(b + 1.5\). As the corner moves farther above \(M_{c}\), the onset of steepening shifts towards larger magnitudes, where progressively fewer events occur. Consequently, the influence of tapering on the estimated b-value becomes less pronounced.

\FloatBarrier
\section{Results}

A real earthquake catalogue is considered complete when the fraction of undetected events above its completeness magnitude \(M_{c}\) is negligible, and incomplete otherwise. In this study, we generate synthetic catalogues with a lower magnitude bound \(M_{\min}\). They are complete when no events are lost to detection above \(M_{\min}\), irrespective of whether their magnitude distribution follows the classical Gutenberg-Richter law or includes tapering.

We generate complete unclustered catalogues with \(M_{\min} = 2.0\), and complete clustered catalogues with \(M_{\min}\) = 1.0, 2.0 or 3.0. Conversely, the incomplete catalogues, which are all clustered (catalogues generated with the epidemic-type aftershock sequence, ETAS, model and mainshock-aftershock sequences), are characterised by the nominal magnitude of 50\% detection \(M_{c}\), which controls the detection probability of the seismic network (Supplementary Material, section ``Clustered catalogues with static and short-term incompleteness''). Since detection is probabilistic~\cite{SchorlemmerWoessner2008} and varies over time~\cite{SchorlemmerEtAl2018}, these catalogues are not strictly complete above \(M_{c}^{static}\). We therefore analyse them without any cutoff magnitude, to test how the estimators handle missing events. Throughout this study, we use \(M_{\min}\) for complete synthetic catalogues, and \(M_{c}\) for nominal magnitude of 50\% detection of incomplete synthetic catalogues.

The results are presented in four settings of increasing complexity, progressing from the case in which the taper is the only departure from the Gutenberg-Richter law, with large complete unclustered catalogues, to the case of individual mainshock-aftershock sequences, in which it is combined with clustering and both static network detection incompleteness (SNDI) and short-term aftershock incompleteness (STAI). For unclustered catalogues, we first show their frequency-magnitude distributions (FMDs), to illustrate the magnitude range affected by tapering. We then compare, for all four settings, the b-value returned by the different estimators with the value of \(b = 1\) used to generate the catalogues. For the Aki-Utsu estimator, the theoretical curve represents the expected bias for a complete catalogue (Fig.~\ref{fig:1}). The effect of tapering on the estimated b-value depends on the position of the corner magnitude relative to a reference magnitude of the catalogue. We quantify this separation using the distance \(M_{x} - M_{\min}\) for complete catalogues, \(M_{x} - M_{c}\) for incomplete catalogues and \(M_{x} - M_{main}\) for aftershock sequences, where the reference magnitude is the lowest magnitude of the catalogue, the nominal magnitude of 50\% detection and the mainshock magnitude, respectively. All analyses were repeated using magnitudes rounded to the nearest 0.1. Unless stated otherwise, the results obtained with binned magnitudes are consistent with those obtained with continuous magnitudes, differing in the estimated b-value by no more than 0.03 on average. The corresponding figures are provided in the Supplementary Material.

\subsection{Unclustered catalogues: asymptotic bias}

\begin{figure}[!htbp]
  \centering
  \includegraphics[width=\linewidth,height=0.70\textheight,keepaspectratio]{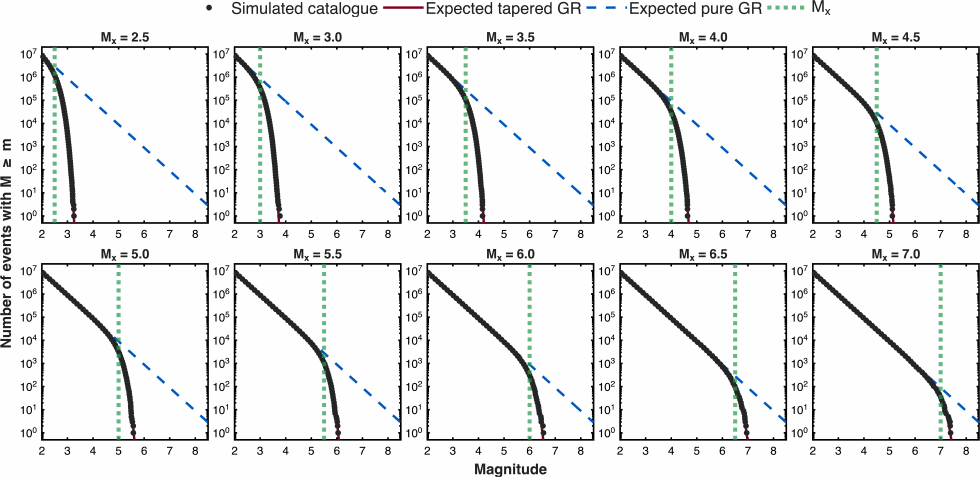}
  \caption[]{\textbf{Frequency-magnitude distributions of simulated unclustered catalogues for different corner magnitudes.} Each panel shows a catalogue of 10\textsuperscript{7} events with continuous magnitudes, b = 1.0 and lowest magnitude \(M_{\min}\) = 2.0, generated from the tapered Gutenberg-Richter law. Black dots give the number of events with magnitude \(M \geq m\). The solid red curve, running beneath the dots, is the expected tapered distribution, the dashed blue line the expected pure Gutenberg-Richter distribution and the dotted green vertical line the corner magnitude \(M_{x}\), which increases from 2.5 (top left) to 7.0 (bottom right) in steps of 0.5.}
  \label{fig:2}
\end{figure}

Figure~\ref{fig:2} shows the FMDs of the ten catalogues, each containing 10\textsuperscript{7} events, with corner magnitudes \(M_{x}\) ranging from 2.5 to 7.0 (Fig.~\ref{fig:S1} for binned magnitudes). In every panel the catalogue follows the expected tapered distribution, bending away from the straight Gutenberg-Richter line. For \(M_{x}\) = 2.5, the FMD is curved across its entire range, with no clear linear segment from which to estimate the b-value. As \(M_{x}\) increases, the bend shifts toward larger magnitudes and affects progressively fewer events. At \(M_{x}\) = 7.0, the FMD is nearly linear over its entire range, with the taper affecting only the largest few hundred events.

\begin{figure}[!htbp]
  \centering
  \includegraphics[width=0.84\linewidth,height=0.70\textheight,keepaspectratio]{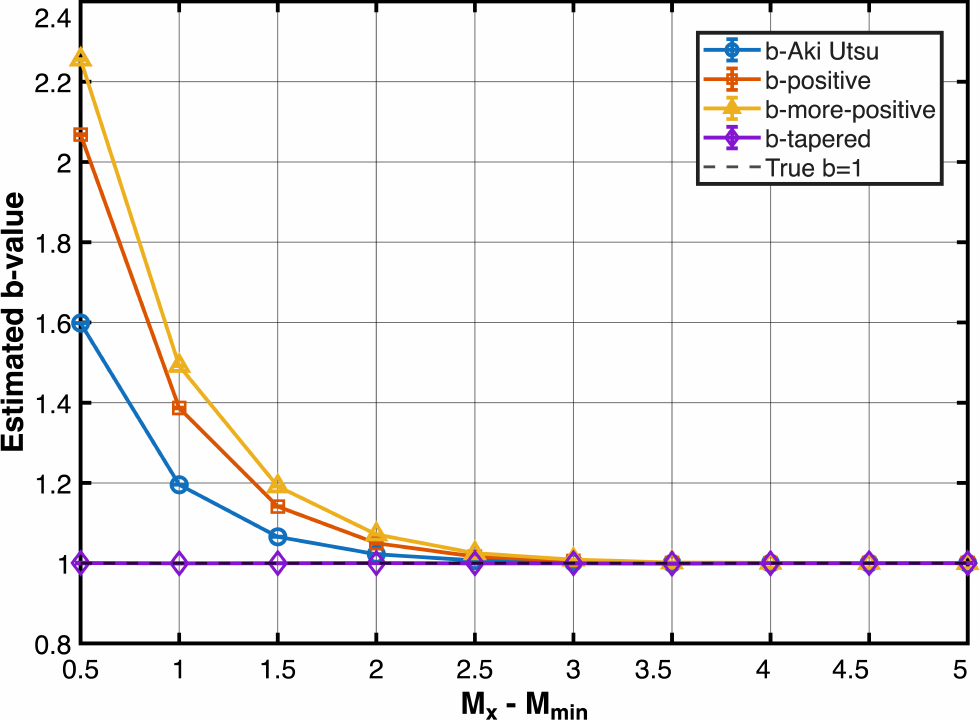}
  \caption[]{\textbf{Estimated b-value as a function of the distance between the corner magnitude and the lowest magnitude of the catalogue.} Estimates obtained for the catalogues of Fig.~\ref{fig:2} with the Aki-Utsu, b-positive, b-more-positive and b-tapered estimators (see legend), plotted against \(M_{x} - M_{\min}\). Error bars give the 1\ensuremath{\sigma} uncertainty of each estimate. The dashed line marks the true b-value = 1.0.}
  \label{fig:3}
\end{figure}

The b-values estimated from these catalogues are shown in Fig.~\ref{fig:3} as a function of \(M_{x} - M_{\min}\) (Fig.~\ref{fig:S2} for binned magnitudes). With 10\textsuperscript{7} events the sampling uncertainty is negligible, as the error bars are smaller than the symbols. Consequently, any deviation from the true b-value (b = 1) can be attributed to bias. All three estimators that assume an untapered Gutenberg-Richter distribution, Aki-Utsu, b-positive and b-more-positive, overestimate b-value when the corner magnitude is close to the lower magnitude bound. This occurs because the downward bend of the FMD reduces the mean number of magnitude units above the lower magnitude bound (Aki-Utsu) and the mean positive magnitude difference (b-positive and b-more-positive), which these estimators interpret as a steeper slope. The overestimate decreases as \(M_{x}\) moves toward larger magnitudes. At \(M_{x} - M_{\min}\) = 0.5 the three estimators return about 1.6, 2.1 and 2.3, respectively. At \emph{M\textsubscript{x}} \ensuremath{-} \emph{M}\textsubscript{min} = 1.0, they return 1.20, 1.39 and 1.49, while at \emph{M\textsubscript{x}} \ensuremath{-} \emph{M}\textsubscript{min} = 2.0 the estimates decrease to 1.02, 1.05 and 1.07. Only for \emph{M\textsubscript{x}} \ensuremath{-} \emph{M}\textsubscript{min} \ensuremath{\geq} 3.0 is the bias of all three estimators approximately 0.01 or less. Thus, the magnitude-difference estimators, originally introduced to reduce sensitivity to incompleteness, are not protected against tapering, and are even more affected by it than Aki-Utsu. In contrast, the b-tapered estimator, which fits the tapered Gutenberg-Richter distribution, returns b = 1.00 for all corner magnitudes, including \(M_{x} - M_{\min}\) = 0.5, where Aki-Utsu, b-positive and b-more-positive overestimate the b-value by 0.6 to 1.3. The Aki-Utsu estimates closely follow the theoretical curve, confirming that the bias arises from the tapered magnitude distribution rather than from the simulation procedure.

\begin{figure}[!htbp]
  \centering
  \includegraphics[width=0.84\linewidth,height=0.70\textheight,keepaspectratio]{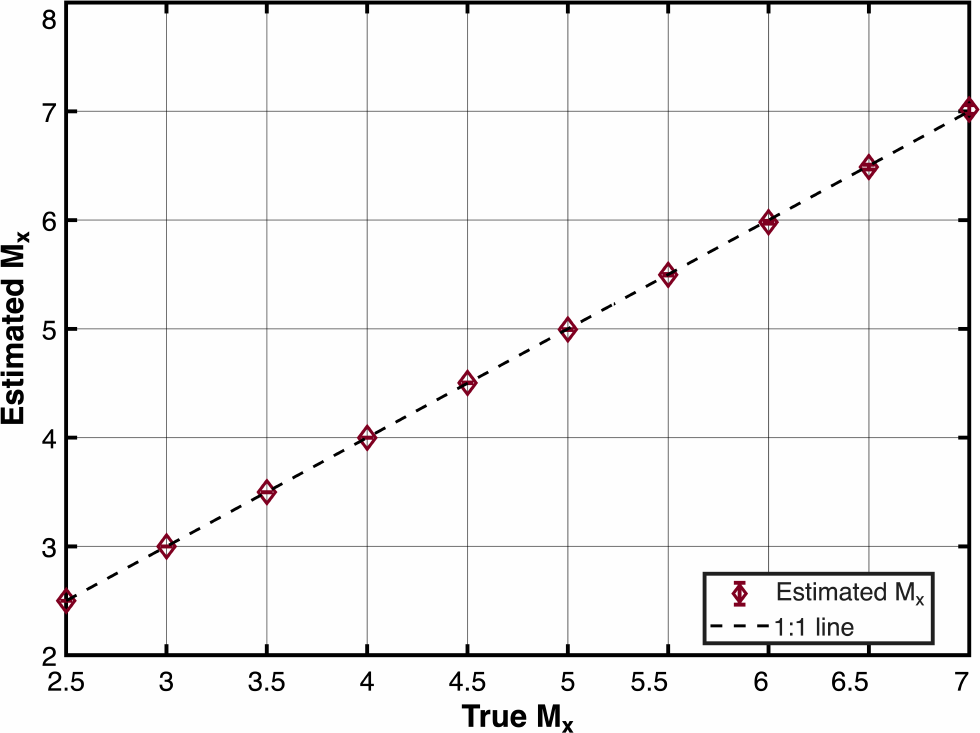}
  \caption[]{\textbf{Corner magnitude estimated with the b-tapered estimator as a function of the true corner magnitude.} Estimates obtained for the catalogues of Fig.~\ref{fig:2}. Markers give the estimates of \(M_{x}\), with error bars showing the 1\ensuremath{\sigma} uncertainty, and the dashed line is the 1:1 line.}
  \label{fig:4}
\end{figure}

The b-tapered estimator also provides the corner magnitude. Figure~\ref{fig:4} shows that the estimated values lie on the 1:1 line for all ten catalogues (Fig.~\ref{fig:S3} for binned magnitudes). With 10\textsuperscript{7} events the joint fit successfully separates the underlying slope of the FMD from its downward bend, thereby recovering the correct b-value and corner magnitude. These results show that, even in a complete catalogue without clustering, tapering alone can produce a substantial upward bias in conventional b-value estimates when the corner magnitude lies within approximately two magnitude units of the lower magnitude bound.

\subsection{Unclustered catalogues: effect of catalogue size}

\begin{figure}[!htbp]
  \centering
  \includegraphics[width=\linewidth,height=0.70\textheight,keepaspectratio]{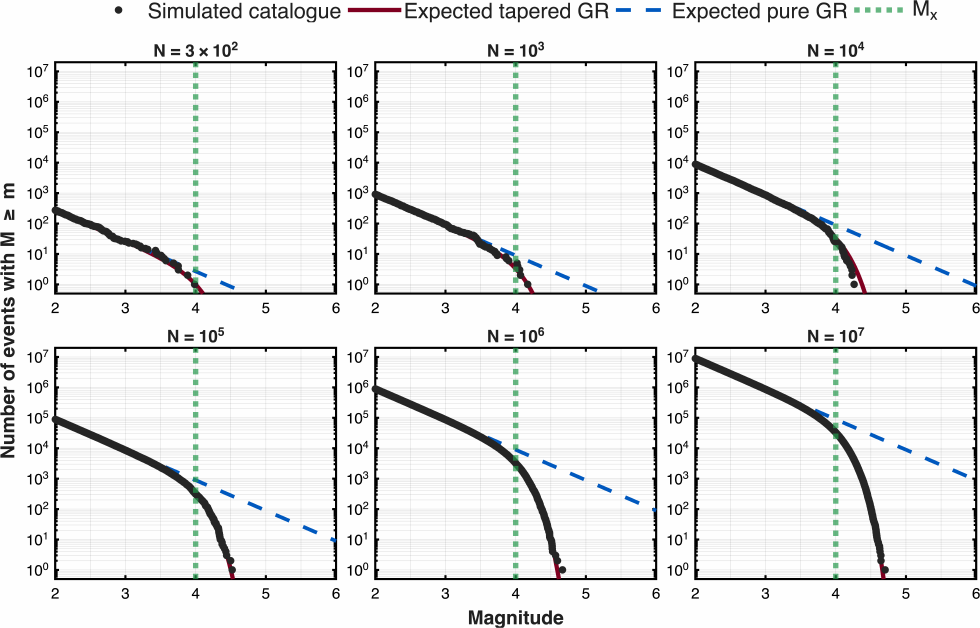}
  \caption[]{\textbf{Frequency-magnitude distributions of simulated unclustered catalogues of increasing size, for a corner magnitude of 4.0.} Each panel shows a catalogue with continuous magnitudes, b = 1.0 and \(M_{\min}\) = 2.0 containing the number of events N indicated in the title, from 300 to 10\textsuperscript{7}. Symbols and lines as in Fig.~\ref{fig:2}; the dotted green vertical line marks the corner magnitude \(M_{x}\).}
  \label{fig:5}
\end{figure}

The bias described above represents the asymptotic behaviour reached for very large catalogues. To investigate how it manifests itself in catalogues of more realistic size, Fig.~\ref{fig:5} shows the FMDs of catalogues of increasing size, from 300 to 10\textsuperscript{7} events, all drawn from the same distribution with \(M_{x}\) = 4.0 (Fig.~\ref{fig:S4} for binned magnitudes). Approximately 10\% of the events lie within one magnitude unit of the corner magnitude or higher. This corresponds to only about 30 events in the catalogue of 300 events and 100 in that of 10\textsuperscript{3} events. These few events determine the downward bend of the FMD, which is visible but difficult to distinguish from sampling fluctuations. The bend becomes well defined for 10\textsuperscript{4} events and from 10\textsuperscript{5} it is sampled in detail.

\begin{figure}[!htbp]
  \centering
  \includegraphics[width=0.84\linewidth,height=0.70\textheight,keepaspectratio]{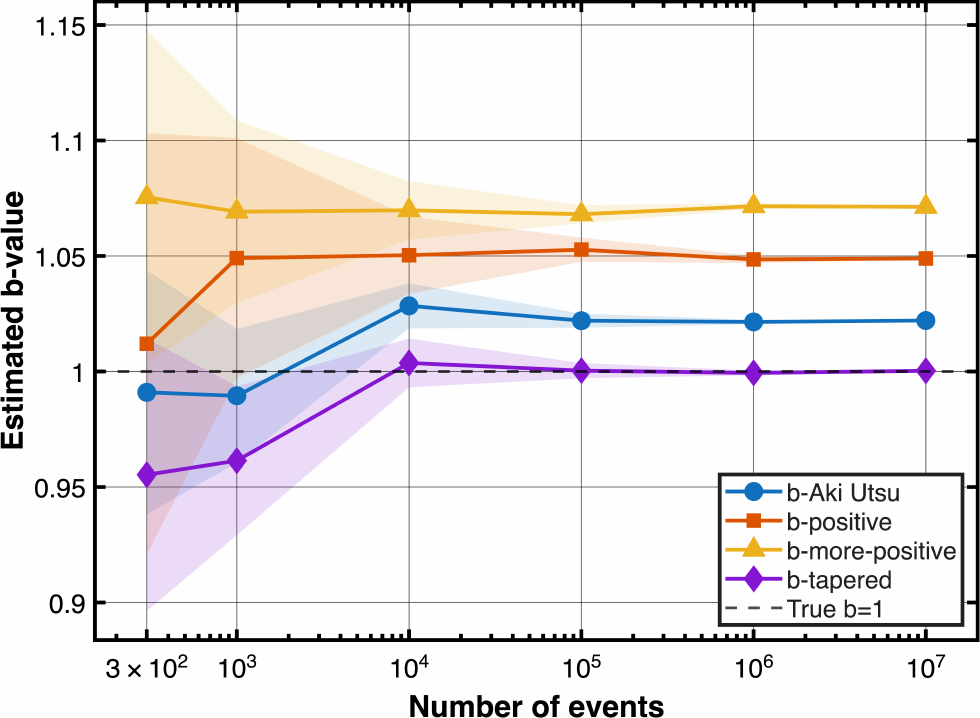}
  \caption[]{\textbf{Estimated b-value as a function of catalogue size for a corner magnitude of 4.0.} Estimates obtained for the catalogues of Fig.~\ref{fig:5}. Estimators and error bars as in Fig.~\ref{fig:3}; the dashed line marks the true b-value = 1.0. The horizontal axis is logarithmic.}
  \label{fig:6}
\end{figure}

The corresponding b-value estimates are shown in Fig.~\ref{fig:6} (Fig.~\ref{fig:S5} for binned magnitudes). In small catalogues the estimates are dominated by sampling variability, whereas in large catalogues the bias of Aki-Utsu, b-positive and b-more-positive becomes the main source of error, while b-tapered is unaffected by it. For \(N = 300\) and \(N = 10\textsuperscript{3}\) events, the estimates are highly variable, with uncertainties of approximately 0.05-0.09 and 0.03-0.05, respectively. These are compatible with or larger than the biases observed for Aki-Utsu, b-positive and b-more-positive in large catalogues (0.02-0.07). At these catalogue sizes, a bias of a few hundredths cannot be distinguished from statistical uncertainty. From \(N = 10\textsuperscript{4}\) onwards, the three estimators converge towards the values obtained for the largest catalogues, while their uncertainties continue to decrease. Thus, the bias does not increase with catalogue size. Rather, it is already present but initially masked by sampling variability, becoming distinguishable at around \(N = 10\textsuperscript{4}\) events. The b-tapered estimator, in contrast, returns \(b = 1.00\) from \(N = 10\textsuperscript{4}\) events.

\begin{figure}[!htbp]
  \centering
  \includegraphics[width=0.84\linewidth,height=0.70\textheight,keepaspectratio]{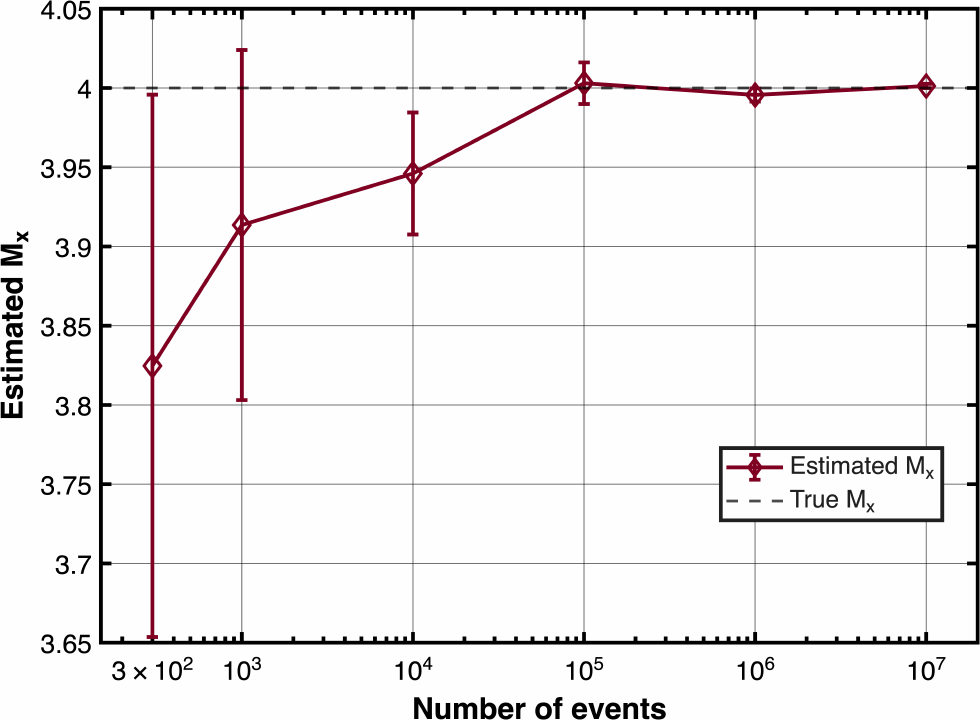}
  \caption[]{\textbf{Corner magnitude estimated with the b-tapered estimator as a function of catalogue size for a true corner magnitude of 4.0.} Estimates obtained for the catalogues of Fig.~\ref{fig:5}. Markers give the estimates of \(M_{x}\), with error bars showing the 1\ensuremath{\sigma} uncertainty, and the dashed line marks the true corner magnitude.}
  \label{fig:7}
\end{figure}

Figure~\ref{fig:7} shows the corner magnitudes estimated jointly with b-value (Fig.~\ref{fig:S6} for binned magnitudes). The estimated corner magnitude reaches 4.00 \ensuremath{\pm} 0.01 for \(N = 10\textsuperscript{5}\) events. For \(N = 10\textsuperscript{4}\), the estimate is 3.95 \ensuremath{\pm} 0.04, whereas the two smallest catalogues, \(N = 300\) and \(N = 10\textsuperscript{3}\), yield lower and less precise values. Thus, the joint estimation of b-value and \(M_{x}\) provides a reliable identification of the corner magnitude from approximately 10\textsuperscript{4} events, coinciding with the catalogue size at which the bias of the three estimators becomes distinguishable from statistical variability. This is not possible with catalogues containing only a few hundred events.

For \(M_{x}\) = 4.5, corresponding to a distance of 2.5 magnitude units from \(M_{\min}\), the behaviour is similar, although the biases are smaller (no more than 0.03 for N \ensuremath{\geq} 10\textsuperscript{5}; Figs.~\ref{fig:S7} and S8). The corner magnitude is more difficult to constrain because fewer events populate the tapered portion of the distribution. Its uncertainty decreases from 0.3 for N = 300 to 0.07 for N = 10\textsuperscript{4} (Fig.~\ref{fig:S9}). The results obtained with binned magnitudes are analogous for this higher corner magnitude (Figs.~\ref{fig:S10}-\ref{fig:S12}).

\subsection{Clustered catalogues with static and short-term incompleteness}

\begin{figure}[!htbp]
  \centering
  \includegraphics[width=\linewidth,height=0.70\textheight,keepaspectratio]{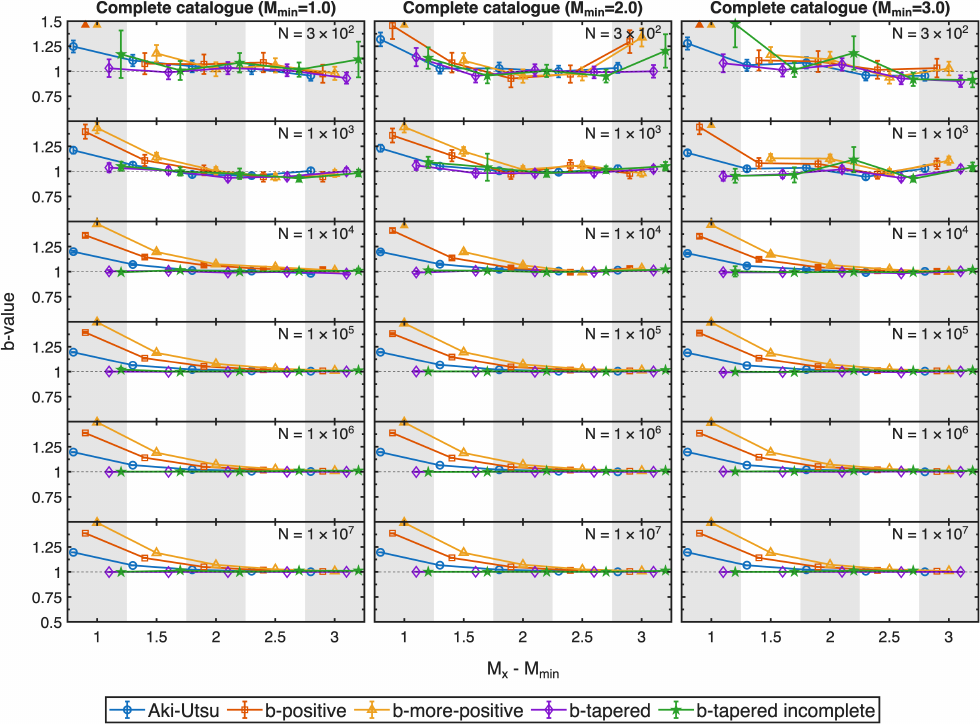}
  \caption[]{\textbf{Estimated b-value for complete clustered catalogues with continuous magnitudes as a function of the corner magnitude, the lowest magnitude and the catalogue size.} Each column corresponds to a lowest magnitude \(M_{\min}\) = 1.0, 2.0 and 3.0 and each row to a catalogue size N, from 3\ensuremath{\times}10\textsuperscript{2} to 10\textsuperscript{7} events. The horizontal axis is \(M_{x} - M_{\min}\). Colours and markers identify the Aki-Utsu, b-positive, b-more-positive, b-tapered and b-tapered incomplete estimators, as in the legend; markers are slightly offset horizontally for readability, and error bars give the 1\ensuremath{\sigma} uncertainty. The dashed horizontal line marks the true b-value = 1.0 and the alternating grey bands separate the corner magnitudes. Triangles at the upper (lower) edge of a panel indicate estimates above (below) the vertical range shown.}
  \label{fig:8}
\end{figure}

Real catalogues are both clustered and incomplete, which are the conditions that magnitude-difference estimators were designed to handle. Figure~\ref{fig:8} shows the b-values estimated from the complete catalogues, with a separate column for each lower magnitude bound \(M_{\min}\) and a row for each catalogue size N. The corresponding values are reported in Fig.~\ref{fig:S13} for binned magnitudes.

Clustering does not substantially change the results. For large N, the three columns in Fig.~\ref{fig:8} are nearly identical, indicating that the bias depends on the distance between \(M_{x}\) and \(M_{\min}\), rather than on their absolute values. For N = 10\textsuperscript{7}, the estimates agree with those obtained from unclustered catalogues to within approximately 0.01 (for example 1.20, 1.39 and 1.49 at \(M_{x} - M_{\min}\) = 1.0). The catalogue size at which the bias becomes distinguishable from statistical variability depends on this distance. At \(M_{x} - M_{\min} = 1.0\), the three estimators are already clearly biased with 300 events. At \emph{M\textsubscript{x}} \ensuremath{-} \emph{M}\textsubscript{min} = 2.0, the bias becomes apparent at approximately 10\textsuperscript{4} events, whereas at \emph{M\textsubscript{x}} \ensuremath{-} \emph{M}\textsubscript{min} = 3.0 this occurs only at around 10\textsuperscript{6} events. Thus, Aki-Utsu, b-positive and b-more-positive are affected by tapering in clustered catalogues to much the same extent as in unclustered catalogues.

The b-tapered estimator removes this bias at all catalogue sizes, with virtually no loss of precision. Its uncertainty is comparable to that of Aki-Utsu (for example median uncertainties 0.033 and 0.031, respectively, at N = 10\textsuperscript{3}). When applied to these complete catalogues, the fifth estimator, b-tapered incomplete, which models the probability of detection, also recovers the b-value within approximately 0.02 for N \ensuremath{\geq} 10\textsuperscript{4}, although it is less precise at small sample sizes (median uncertainty of 0.09 compared with 0.06 for b-tapered at N = 300).

\begin{figure}[!htbp]
  \centering
  \includegraphics[width=\linewidth,height=0.70\textheight,keepaspectratio]{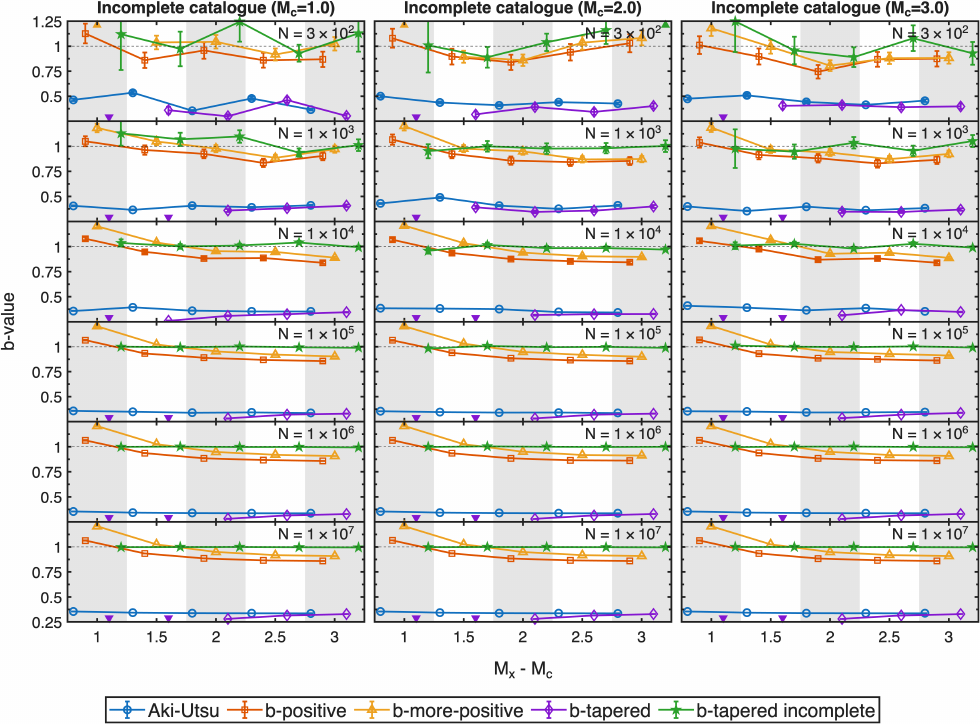}
  \caption[]{\textbf{Same as Fig.~\ref{fig:8} for incomplete catalogues, affected by static (SNDI) and short-term aftershock (STAI) incompleteness.} Each column corresponds to a nominal magnitude of 50\% detection \(M_{c}\) = 1.0, 2.0 and 3.0, each row to the number N of detected events, and the horizontal axis is \(M_{x} -  M_{c}\). These catalogues are labelled as incomplete in the panel titles and are analysed without cutoff magnitude. Estimators, markers, error bars, dashed line, grey bands and triangles as in Fig.~\ref{fig:8}.}
  \label{fig:9}
\end{figure}

Figure~\ref{fig:9} shows the corresponding results for incomplete catalogues, with N denoting the number of detected events (Fig.~\ref{fig:S14} for binned magnitudes). The results change substantially. Although the three columns remain practically identical, most estimators now produce values far from the true b-value. Aki-Utsu estimates collapse to 0.34-0.36 for N \ensuremath{\geq} 10\textsuperscript{5} regardless of the corner magnitude. This downward bias arises because the underrepresentation of small events increases the mean magnitude and makes the catalogue appear relatively depleted in small earthquakes. The b-tapered estimator performs even worse, as it cannot account for the missing small events. At N = 10\textsuperscript{7}, it returns values between 0.075 and 0.33 and reaches the lower bound imposed in the fit (0.075) in several catalogues.

The magnitude-difference estimators are considerably more robust to incompleteness, as expected, but their estimates remain biased. When the corner magnitude is sufficiently far above \(M_{\min}\), so that tapering has little effect, b-positive and b-more-positive return 0.86 and 0.91, respectively, at N = 10\textsuperscript{7} and \(M_{x} - M_{c}\) = 3.0. Thus, incompleteness produces residual downward biases of 0.14 and 0.09. As the corner magnitude approaches \(M_{c}\), tapering shifts the estimates upwards, partially compensating for the downwards bias caused by incompleteness. For example, b-more-positive returns 1.03 at \(M_{x} - M_{c}\) = 1.5, while b-positive returns 1.06 at \emph{M\textsubscript{x}} \ensuremath{-} \emph{M\textsubscript{c}} = 1.0. However, at this latter value, b-more-positive returns 1.21, whereas at \emph{M\textsubscript{x}} \ensuremath{-} \emph{M\textsubscript{c}} = 2.0 it returns 0.95. These occasional agreements with the true b-value result from the partial cancellation of two biases with opposite signs. They are therefore coincidental and cannot be relied upon in real catalogues, for which the corner magnitude is generally unknown.

The b-tapered incomplete estimator, which jointly fits the corner magnitude and the detection function along with b-value, recovers the true value across all tested distances and lower magnitude bounds. For N \ensuremath{\geq} 10\textsuperscript{5}, all estimates lie within 0.02 of b = 1, while for N = 10\textsuperscript{4} they lie within approximately 0.04 (Fig.~\ref{fig:9}). Its main limitation is the number of detected events. The uncertainty is approximately 0.02 at N = 10\textsuperscript{4}, increasing to 0.06 at N = 10\textsuperscript{3} and 0.16 at N = 300. Below approximately 10\textsuperscript{3} events, the estimates become too uncertain to be useful. Within the range of conditions investigated here, b-tapered-incomplete is therefore the only estimator that consistently recovers the true b-value in incomplete clustered catalogues, provided that at least 10\textsuperscript{4} events are available. The results obtained with binned magnitudes are analogous.

\subsection{Mainshock-aftershock sequences}

The last setting considers individual aftershock sequences, in which incompleteness has both a static component (SNDI) and a time-dependent component following the mainshock (STAI), whose size and duration increase with mainshock magnitude. Fig.~\ref{fig:10} shows the estimated b-values, while Fig.~\ref{fig:S15} presents the corresponding results for binned magnitudes. Each sequence is analysed in two ways, corresponding to the two columns of Fig.~\ref{fig:10}. In the first, the catalogue is analysed as generated, without applying a magnitude cut-off, to assess how estimators handle missing events. In the second, events below the maximum-curvature magnitude \(M_{c}^{maxc}\) are discarded. This second analysis serves two purposes. First, Aki-Utsu and b-tapered assume a complete catalogue and are commonly applied after removing events below an estimate of the completeness magnitude. The maximum-curvature magnitude is one of the most widely used estimates for this purpose, although it is only approximate and can underestimate the completeness magnitude~\cite{WoessnerWiemer2005}. More rigorous methods based on the probability of detecting an earthquake exist~\cite{SchorlemmerWoessner2008,SchorlemmerEtAl2018}, but the wide use of the maximum-curvature magnitude makes the right column representative of the usual application of these estimators. Second, applying this cut-off brings the lower magnitude bound closer to the corner magnitude. This can make the effect of tapering more apparent once the most incomplete part of the catalogue has been removed.

Without a magnitude cut-off (Fig.~\ref{fig:10}, left column), the estimated b-values show little dependence on the corner magnitude and are consistently below the true value. Aki-Utsu returns values between 0.24 and 0.38, while b-tapered gives values between 0.10 and 0.33, similarly to the results obtained for incomplete clustered catalogues. The magnitude-difference estimators perform better, with b-positive returning 0.83-0.89 and b-more-positive 0.88-0.96, for mainshock magnitudes of 5 or larger. These values are comparable to the underestimates obtained for incomplete clustered catalogues, with distant corner magnitudes (0.86 and 0.91, respectively). In these sequences, the corner magnitude lies at least two magnitude units above the nominal magnitude of 50\% detection of \(M_{c} = 1.0\). Tapering therefore affects relatively few large events, while the underestimation of small events, which make up most of the catalogues, dominates the estimates.

The effect of tapering becomes apparent only for a mainshock magnitude of \(M_{main}\) = 4, for which the corner magnitudes (2.0-3.5) lie 1.0-2.5 magnitude units above \(M_{c}\). In this case, b-positive increases from 0.86 to 1.08 as the distance \(M_{x} - M_{main}\) varies from -0.5 to -2.0, following the behaviour observed in incomplete clustered catalogues at the same distance between the corner and the nominal magnitude of 50\% detection. The b-tapered incomplete estimator is the most stable for \(M_{main}\) = 4, returning values between 0.95 and 0.99. However, its estimates decrease as the mainshock magnitude increases, reaching 0.83-0.90 for a mainshock magnitude of 5 and 0.74-0.81 for magnitudes of 6 and 7. This behaviour is expected because the estimator assumes a static detection function and cannot account for the time-dependent loss of small events introduced by STAI. This loss becomes more pronounced as the mainshock magnitude increases, since both the increase in detection magnitude and its duration become larger. Applying the maximum-curvature cut-off \(M_{c}^{maxc}\) (Fig.~\ref{fig:10}, right column) improves the estimates, although the improvement varies among estimators. The cut-off magnitudes increase from 1.1 for \(M_{main}\) = 4 to 2.5-2.8 for \(M_{main}\) = 7, reflecting the stronger STAI associated with larger mainshocks. For \(M_{main}\) \ensuremath{\geq} 5, b-positive and b-more-positive now return values close to the true b-value (0.91-1.04 and 0.94-1.07, respectively), with little dependence on mainshock magnitude. Aki-Utsu and b-tapered, in contrast, remain substantially below the true b-value, returning 0.64-0.86. Thus, a cut-off at the maximum-curvature magnitude does not guarantee catalogue completeness. Events remain undetected above the cut-off, particularly shortly after the mainshock, and estimators that assume completeness cannot account for these missing events. The b-tapered incomplete estimator remains within 0.13 of the true b-value, returning 0.87-1.04, although its uncertainties are larger than those of other estimators (0.02-0.08).

For \(M_{main}\) = 4, however, applying the cut-off also has a cost. The corner magnitudes of these sequences are relatively low (\(M_{x}\) from 2.0 to 3.5), and the cut-off at 1.1 leaves them only 0.9 to 2.4 magnitude units above the lowest magnitude bound used in the analysis. This places them in a range where tapering produces a substantial bias, as shown for complete catalogues. The estimates consequently rise as the corner magnitude is lowered. For \(M_{x} - M_{main}\) = \ensuremath{-}2.0, b-positive and b-more-positive return 1.53 and 1.64, close to the estimates for complete catalogues with the same corner-to-threshold separation. Aki-Utsu also increases, reaching 1.18. At \ensuremath{-}0.5, by contrast, the two magnitude-difference estimators return 1.01 and 1.03. The b-tapered estimator, which accounts for tapering, does not show the same upward shift and returns 0.85-0.89, but remains negatively biased because events are still missed above the cut-off. A weaker version of this effect is also visible for \(M_{main}\) = 5 at \(M_{x} - M_{main}\) = \ensuremath{-}2.0, where b-positive and b-more positive return 1.04 and 1.07. Only b-tapered incomplete remains close to the true b-value for \(M_{main}\) = 4, returning 0.96-0.98, although with uncertainties reaching 0.12.

These results show that in aftershock sequences, the conventional approach of removing events below an estimated completeness magnitude is not neutral with respect to tapering. Although the cut-off reduces the effect of incompleteness, it can also increase the bias caused by tapering. Figure~\ref{fig:11}A summarises the conditions under which each estimator recovers the true b-value in our experiments.

\FloatBarrier
\section{Discussions}

Several methods are available for estimating the slope of power-law distributions. Among the earliest developed specifically for the b-value of the Gutenberg-Richter law, the Aki-Utsu estimator provides a straightforward approach, when earthquakes are reliably recorded above a known threshold, the magnitude of completeness (Mc), and their magnitudes follow the Gutenberg-Richter law. It uses all events above Mc and estimates the slope from their mean magnitude~\cite{Aki1965,Utsu1965}. After a large earthquake, however, the signals from larger earthquakes can obscure smaller aftershocks, increasing the effective completeness magnitude and making the maximum-likelihood estimation of the b-value challenging.

This limitation motivated the development of b-positive, which uses positive magnitude differences between successive events, and b-more-positive, which also considers pairs of events separated by smaller events to improve statistical stability and efficiency~\cite{vanderElst2021,LippielloPetrillo2024,BiondiniEtAl2026}. Both approaches can provide more reliable estimates when small aftershocks are intermittently missed, as commonly occurs during seismic sequences.

All these methods assume that magnitudes follow the Gutenberg-Richter law above the completeness threshold. However, departures from this law, including subcritical behaviour, are frequently observed, particularly in mining and induced seismicity~\cite{LiAvouac2026} and when short transients are utilized to assess the slope of the frequency-magnitude distribution~\cite{ZaccagninoGulia2026}. Our results show how these departures affect b-value estimates when large earthquakes become less frequent than predicted by the Gutenberg-Richter law for physical reasons.

In a complete catalogue, a corner magnitude Mx close to the lower magnitude threshold reduces the mean magnitude and consequently increases the Aki-Utsu estimate (Fig.~\ref{fig:1}). It also narrows the magnitude range over which the frequency-magnitude distribution follows an approximately straight line (Fig.~\ref{fig:2}). The effect is even more pronounced for magnitude-difference estimators. If successive magnitudes are sampled independently from a Gutenberg-Richter distribution, the expected size of a positive magnitude difference is independent of the magnitude of the starting event. Near the corner magnitude, however, large upward steps become less likely as the starting magnitude increases. Both positive-difference estimators interpret these shorter steps as evidence of a steeper slope, with b-more-positive showing the largest upward bias in complete catalogues (Fig.~\ref{fig:3}). When the catalogue contains enough events to resolve the taper, b-tapered can recover both the underlying slope and the corner magnitude, provided that the effect of incompleteness is negligible (Figs.~\ref{fig:3} and 4).

The ability to identify tapering also depends on catalogue size. This dependence is not uniform across the frequency-magnitude distribution. A catalogue may contain enough moderate-magnitude events to estimate the slope but too few large events to constrain the corner magnitude (Figs.~\ref{fig:5}-7). When the sampled magnitudes show little curvature, a wide range of corner magnitudes, including the untapered Gutenberg-Richter limit, can fit the same observations equally well~\cite{KaganSchoenberg2001,LiAvouac2026}. The largest recorded magnitude alone is therefore insufficient to determine whether tapering is present. Clustering, in contrast, has little effect on the results of this comparison. In complete clustered catalogues, Aki-Utsu performs well when tapering is weak, whereas b-tapered recovers the underlying slope even when the corner magnitude is close to the lower magnitude threshold, with comparable precision (Fig.~\ref{fig:8}).

When a catalogue is clearly incomplete, Aki-Utsu underestimates the b-value because the preferential loss of small events increases the mean magnitude. Fitting a tapered distribution without accounting for incompleteness can produce an even stronger downward bias, since b-tapered assumes that all events above the lower magnitude threshold have been recorded. In complete clustered catalogues, b-positive and, particularly, b-more-positive provide more stable estimates when the corner magnitude lies well above the completeness threshold. As the corner magnitude approaches completeness, however, the upward bias caused by tapering can partly compensate for the downward bias caused by missing small events. An estimate close to the true b-value can therefore conceal the presence of both effects (Fig.~\ref{fig:9}).

The b-tapered-incomplete estimator addresses this problem by accounting for both processes, fitting a detection function for small earthquakes and a corner magnitude for large ones. Other approaches have also incorporated magnitude-dependent detection functions~\cite{OgataKatsura1993,LaporteEtAl2025}. In our incomplete clustered catalogues, b-tapered-incomplete provides the most reliable estimates when the catalogue is both incomplete and tapered. However, in short catalogues, the additional parameters make the slope estimate more uncertain but still compatible with the true value.

\begin{figure}[!htbp]
  \centering
  \includegraphics[width=\linewidth,height=0.70\textheight,keepaspectratio]{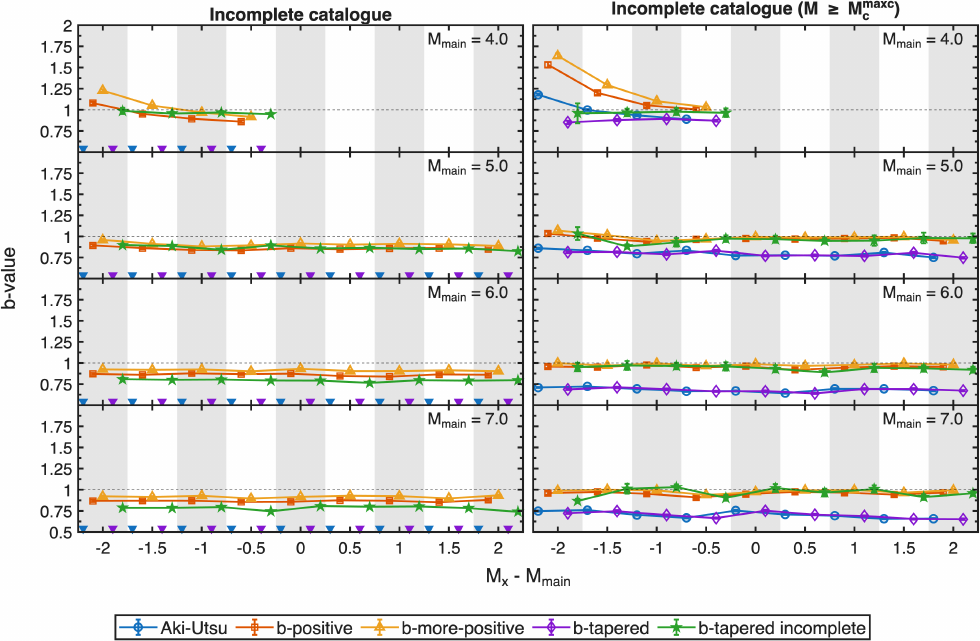}
  \caption[]{\textbf{Estimated b-value for simulated aftershock sequences as a function of the distance between the corner magnitude and the mainshock magnitude.} Each row corresponds to a mainshock magnitude \(M_{main}\) from 4.0 to 7.0, with nominal magnitude of 50\% detection \(M_{c}\) = 1.0. Each catalogue contains 10\textsuperscript{4} detected aftershocks in the first 3 days of the sequence and is affected by SNDI and STAI (incomplete catalogue). The horizontal axis is \(M_{x} - M_{main}\). The left column shows the estimates obtained without cutoff magnitude and the right column those obtained above the maximum-curvature magnitude \(M_{c}^{maxc}\). Estimators, markers, error bars, dashed line and triangles as in Fig.~\ref{fig:8}. Magnitudes are continuous.}
  \label{fig:10}
\end{figure}

Aftershock sequences introduce a further complication because the detection threshold changes rapidly after the mainshock. A single detection function may therefore provide a poor description of the sequence, even when many earthquakes are available. In these conditions, b-positive and b-more-positive perform particularly well when applied above the peak of the magnitude histogram and when the corner magnitude is sufficiently high (Fig.~\ref{fig:10}). When the corner is closer to the lower magnitude threshold, raising the cutoff removes some of the incompleteness but also reduces the magnitude range available for estimating the Gutenberg--Richter slope. The resulting positive-difference estimates can then become substantially higher.

\begin{figure}[!htbp]
  \centering
  \includegraphics[width=\linewidth,height=0.70\textheight,keepaspectratio]{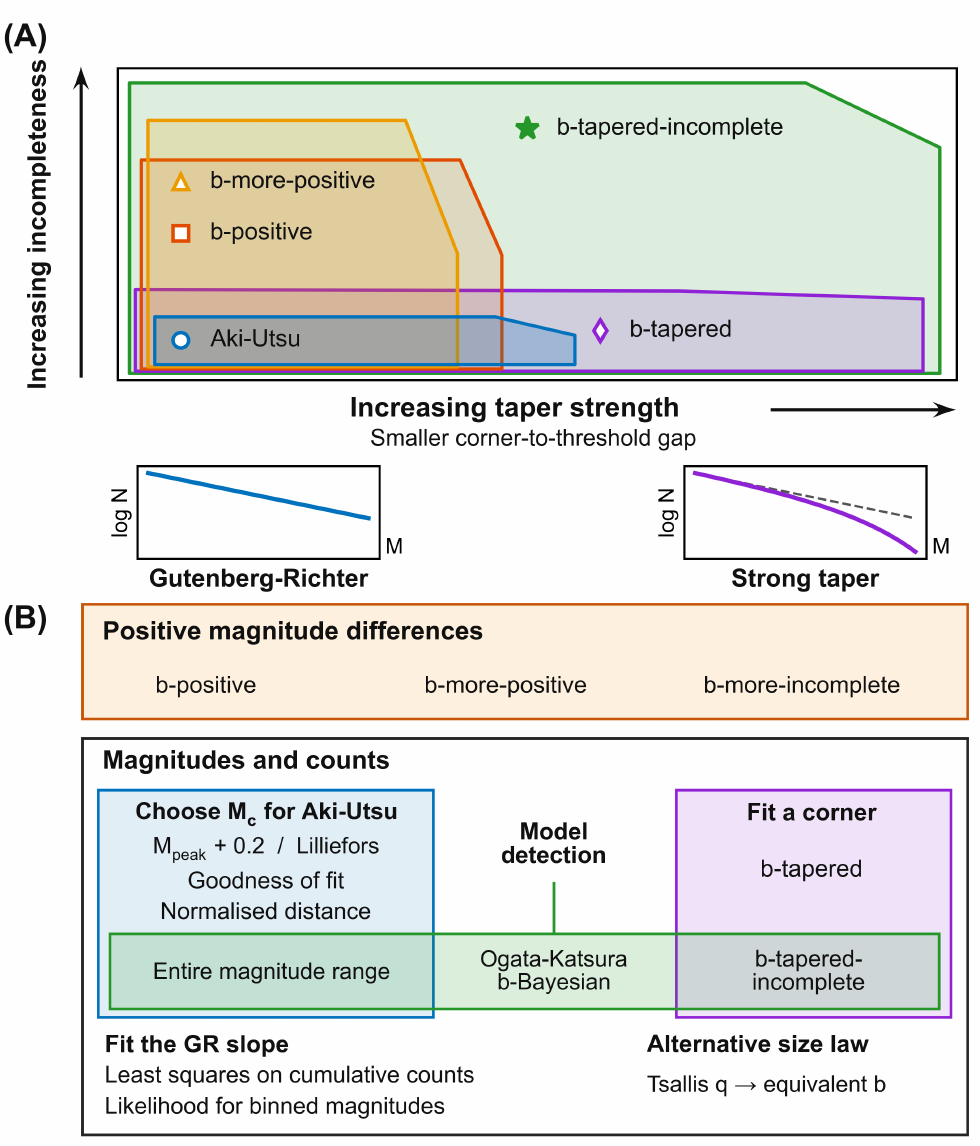}
  \caption[]{\textbf{b-value estimator: a visual guide to its choice.} (A) Each shaded area of the incompleteness-tapering phase space shows where an estimator can recover the b-value correctly. A region extending farther right indicates greater tolerance of tapering, and one extending higher indicates better tolerance of incompleteness. Boundaries are qualitative (Figs.~\ref{fig:3}, 8-10). The green region assumes that the detection curve describes the analysed period and enough events sample the taper. (B) Overlapping sets identify methods that share assumptions or observations. For Aki-Utsu, the cutoff can be chosen by goodness of fit~\cite{WiemerWyss2000}, Lilliefors~\cite{HerrmannMarzocchi2021}, or, for instance, normalised distance~\cite{Lombardi2021}. The entire-magnitude-range method also fits the detection curve~\cite{WoessnerWiemer2005}. Other approaches model detection directly~\cite{OgataKatsura1993,LaporteEtAl2025}, fit b to grouped magnitudes~\cite{Bender1983,TintiGasperini2024}, or derive an equivalent b from the Tsallis parameter q (e.g.,~\cite{Telesca2012}).}
  \label{fig:11}
\end{figure}

In the same setting, b-tapered-incomplete can account for a low corner magnitude, but its estimates can be affected by the rapid temporal changes in detection. This limitation arises because the method uses a static detection function, whereas the detection threshold increases after the mainshock and subsequently decreases. Taken together, these results show that no single estimator is best suited to all applications of the Gutenberg--Richter b-value. The choice of estimator depends on the properties of the catalogue, particularly its degree of incompleteness, the presence of tapering in the frequency--magnitude distribution, and temporal variations in the detection threshold. Fig.~\ref{fig:11} summarizes the conditions under which the different estimators recover the underlying b-value.

The choice of estimator is particularly important when interpreting changes in the b-value in terms of physical processes (Fig.~\ref{fig:11}A). In a mine or a reservoir, for example, the volume of rock brought close to failure may limit rupture growth, producing a corner magnitude that can be resolved in a sufficiently complete catalogue. If this volume expands, the corner magnitude may increase, causing an estimate of b that assumes no tapering to decrease even if the slope at smaller magnitudes remains unchanged~\cite{ZaccagninoGulia2026}. The Groningen gas field illustrates the difficulty of distinguishing these possibilities. Tapered and untapered models provided comparable fits over part of the extraction-induced catalogue~\cite{MuntendamBosGrobbe2022}, yet they can imply different rates of damaging earthquakes beyond the observed magnitude range.

More generally, as illustrated in Fig.~\ref{fig:11}B, methods applied to the same magnitudes can lead to different conclusions depending on whether they account for a corner magnitude. When the largest recorded events are insufficient to constrain the presence or position of the corner, we recommend reporting exceedance rates under both the tapered and untapered models. This makes explicit how strongly the resulting estimates depend on the assumed behaviour of the upper tail of the magnitude distribution.

\FloatBarrier
\section{Conclusions}

The methods for the estimation of the b-value of the Gutenberg-Richter law that are more resistant to the loss of small events can also be the most strongly affected by physical tapering of the magnitude distribution.~

Aki-Utsu, b-positive and b-more-positive converge towards the same underlying slope as the corner magnitude moves to higher values but increasingly overestimate it as the corner approaches the lower magnitude threshold, particularly when \(M_{x} - M_{c} \leq 2 - 3\) (Figs.~\ref{fig:1}--3).

In complete catalogues, fitting a tapered Gutenberg--Richter distribution is therefore the most reliable way to recover the underlying b-value, provided that enough events are available to constrain the taper. Even when the upper tail is poorly sampled and the corner magnitude cannot be precisely determined, the slope can still be recovered (Figs.~\ref{fig:4}--8). When the catalogue is incomplete, the detection process must also be accounted for, for example through a magnitude-dependent detection function.

Our results show that the b-tapered-incomplete estimator provides the most reliable estimates when both incompleteness and tapering are present, provided that the catalogue contains enough events to constrain both the detection function and the upper tail of the distribution (Fig.~\ref{fig:9}). However, its performance deteriorates when the detection threshold changes rapidly over time, as in aftershock sequences (Fig.~\ref{fig:10}).

Overall, interpreting b-value variations throughout the seismic cycle in terms of changes in physical conditions remains challenging. No single estimator provides reliable results across the full range of catalogue completeness and upper-tail behaviours considered here. The choice of estimator should instead reflect these characteristics, so that potential sources of bias can be identified and minimized (Fig.~\ref{fig:11}A).

\FloatBarrier
\section*{Data and code availability}

No data are used for this research. The MATLAB codes used in this study are available from the first author Emanuele Biondini upon reasonable request.

\FloatBarrier
\section*{Author contributions}

D.Z. conceived the study and developed the theoretical framework. E.B. and D.Z. performed the analyses and wrote the manuscript. E.B. wrote the simulation and estimation codes and prepared the figures. D.S. contributed to the modelling of the detection function and to the interpretation of the results, and revised the manuscript. L.G. supervised the research and acquired the funding. All authors reviewed and approved the final manuscript.

\FloatBarrier
\section*{Acknowledgments}
The authors thank Paolo Gasperini for stimulating discussions.

This research was partially supported by the European Research Council (ERC) Advanced Grant awarded to Laura Gulia for the project ``Forecasting and understanding the seismic cycle through b-value'' (FARIA, grant agreement no. 101200403). \emph{Views and opinions expressed are however those of the authors only and do not necessarily reflect those of the European Union or the European Research Council. Neither the European Union nor the granting authority can be held responsible for them.}

The authors used DeepSeek to assist with improving the fluency of the manuscript. The authors take full responsibility for the analyses, their interpretation and the final content of the manuscript.

\FloatBarrier
\section{Methods}
We generated synthetic catalogues with known parameters to isolate the effects of corner magnitude and catalogue incompleteness on b-value estimates. Magnitudes were drawn from the tapered Gutenberg-Richter (TGR) distribution with b = 1.0 using the tapering by Kagan~\cite{Kagan2002}. This formulation requires no rejection step and imposes no hard upper magnitude limit~\cite{VereJonesEtAl2001,Kagan2002}. Binned magnitudes were obtained by rounding continuous values to the nearest 0.1 magnitude unit. For a generation threshold \(M_{gen}\), that is, the lowest magnitude generated, and for \(x =  M -  M_{gen}\), the number of magnitude units above it, the survival function is

\begin{equation}
\label{eq:main7}
S(x) = \exp( - \beta x)\exp\left\lbrack - \frac{10^{1.5x} - 1}{10^{1.5\left( M_{x} - M_{\text{gen}} \right)}} \right\rbrack,
\end{equation}

where \(\beta = b\ln(10)\).

We varied the corner magnitude Mx and progressively introduced additional sources of complexity, including finite catalogue size, earthquake clustering, static network detection incompleteness (SNDI), and short-term aftershock incompleteness (STAI;~\cite{HelmstetterEtAl2006}). We considered four settings:

1) Large complete unclustered catalogues, used to investigate the asymptotic bias, that is, the bias that persists when the sampling uncertainty is negligible.

2) Complete unclustered catalogues with increasing sample size.

3) ETAS clustered catalogues with increasing sample size, considering both complete and incomplete versions, the latter affected by SNDI and STAI.

4) Individual mainshock-aftershock sequences, in which incompleteness is dominated by STAI, but also includes SNDI.

Incomplete catalogues were generated probabilistically using a detection probability that combines a static Gaussian detection function with the time-dependent STAI threshold~\cite{BiondiniEtAl2026}. Simulations started from a magnitude threshold 1.05 units below \(M_{c}\). The background rate and ETAS productivity constant were recalibrated to maintain a branching ratio of n=0.8, preventing the number of simulated events from diverging. The aftershock sequences contained N=10\^{}4 detected aftershocks during the first three days. Mainshocks were excluded, and only sequences in which no aftershock exceeded the mainshock magnitude were retained.

We applied five b-value estimators to both continuous and binned magnitudes.

1) The Aki-Utsu estimator is

\begin{equation}
\label{eq:main8}
b = \frac{\log_{10}e}{\left\langle M \right\rangle - M_{t}}
\end{equation}

where \(M_{t}\) is the lower magnitude threshold used in the analysis and \(\left\langle M \right\rangle\) is the mean magnitude of the selected events. A half-bin correction was applied to binned magnitudes~\cite{Utsu1965,Bender1983}, whereas no correction was applied to continuous magnitudes~\cite{Aki1965}.

2) b-positive~\cite{vanderElst2021} and 3)~b-more-positive~\cite{LippielloPetrillo2024}. Both estimators use retained positive magnitude differences \(d \geq \Delta M_{\min} = 0.1\). For continuous magnitudes, the b-value was calculated as

\begin{equation}
\label{eq:main9}
b = \frac{1}{\left\lbrack \ln(10)\left( \left\langle d \right\rangle - \Delta M_{\text{min}} \right) \right\rbrack}
\end{equation}

and for binned magnitudes the equivalent expression of Tinti \& Gasperini~\cite{TintiGasperini2024}.

4) b-tapered and 5) b-tapered-incomplete, both based on the TGR distribution, jointly estimate b-value and Mx by maximum likelihood~\cite{KaganSchoenberg2001,Kagan2002}. For binned magnitudes, the probability of an event falling within bin \(j\), with lower and upper boundaries \(L_{j}\) and \(U_{j}\), respectively, is given by \(p_{j} =  S\left( L_{j} -  M_{t} \right) -  S\left( U_{j} -  M_{t} \right)\) and the log-likelihood is

\begin{equation}
\label{eq:main10}
LL\left( b,M_{x} \right) = \sum_{j}{n_{j}\ln\left( p_{j} \right)}
\end{equation}

where \(n_{j}\) is the number of events in bin \(j\). For continuous magnitudes, the corresponding probability density was used.

The b-tapered-incomplete estimator additionally accounts for catalogue incompleteness through a Gaussian detection function \(q(m) =  \Phi\lbrack(m -  \mu)/\sigma\rbrack\), where \ensuremath{\Phi} is the standard normal cumulative distribution function, following the approach of Ogata \& Katsura~\cite{OgataKatsura1993}. It jointly estimates b-value, Mx, \(\mu \) and \(\sigma\), which are the magnitude detected with 50\% probability and the width of the transition from non-detection to detection, respectively. Numerical integration was used to evaluate the likelihood, and uncertainties were estimated using 1000 bootstrap resamples. The optimization was performed using the Nelder--Mead algorithm~\cite{NelderMead1965}, with the constraint that b-value cannot be lower than 0.075.

Estimates were calculated only for catalogues containing at least 50 events above the relevant lower magnitude threshold. Complete catalogues were analysed using \(M_{\min}\) as the lower threshold, whereas incomplete catalogues were analysed without applying an additional magnitude cutoff. Aftershock sequences were also analysed after removing events below the maximum-curvature magnitude, defined as the magnitude of the most populated bin of the non-cumulative frequency-magnitude distribution~\cite{WiemerWyss2000}.

\FloatBarrier

\bibliography{references}

\clearpage
\setcounter{figure}{0}
\renewcommand{\thefigure}{S\arabic{figure}}
\renewcommand{\theHfigure}{supp.\arabic{figure}}
\setcounter{equation}{6}
\renewcommand{\theHequation}{supp.\arabic{equation}}
\pdfbookmark[0]{SUPPLEMENTARY MATERIAL}{supplement}

\begingroup
{\Titlefont SUPPLEMENTARY MATERIAL\par}
\medskip
{\SubTitlefont for\par}
\smallskip
{\SubTitlefont Which b-value estimator works best? A guide to incomplete and tapered seismic catalogues\par}
\bigskip
{\Authorfont Emanuele Biondini\textsuperscript{1}, Davide Zaccagnino\textsuperscript{2,3}, Danijel Schorlemmer\textsuperscript{4,5} and Laura Gulia\textsuperscript{1}\par}
\medskip
{\addressfont
\textsuperscript{1}Department of Earth Sciences, University of Pisa, Pisa, Italy\par
\textsuperscript{2}Institute of Risk Analysis, Prediction and Management (Risks-X), Academy for Advanced Interdisciplinary Studies, Southern University of Science and Technology, Shenzhen, China\par
\textsuperscript{3}Istituto Nazionale di Geofisica e Vulcanologia, Rome, Italy\par
\textsuperscript{4}Swiss Seismological Service, ETH Zürich, Zürich, Switzerland\par
\textsuperscript{5}GFZ Helmholtz Centre for Geosciences, Potsdam, Germany\par
}
\endgroup

\FloatBarrier
\section*{Detailed methods}

To isolate the effect of corner magnitude and incompleteness on b-value estimates, we simulated synthetic catalogues with known parameters. Magnitudes follow the tapered Gutenberg-Richter (TGR) law of Eq.~\eqref{eq:main3}~\cite{VereJonesEtAl2001,Kagan2002} with b = 1.0, so systematic differences from 1.0 reflect simulation conditions rather than unknown data properties. We varied the corner magnitude Mx widely: when Mx is close to the lowest catalogue magnitude, the bend of the frequency-magnitude distribution (FMD) lies just above it and involves most events; when Mx is much larger, the bend is confined to the few largest events, and the FMD is almost indistinguishable from a Gutenberg-Richter law over most of the range. We then added realism one component at a time - finite sample size, clustering, static network incompleteness (SNDI), and short-term aftershock incompleteness (STAI) - to separate taper-induced bias from each factor's effect and assess whether they add up, mask, or amplify one another. Four settings were considered:

(i) large unclustered catalogues, complete above \(M_{\min}\), giving each estimator's asymptotic bias;

(ii) complete unclustered catalogues of increasing size, showing how bias emerges from sampling fluctuations and when it becomes detectable;

(iii) clustered catalogues generated with the epidemic-type aftershock sequence (ETAS) model, of increasing size, complete and incomplete (missing some smallest events because of SNDI and STAI);

and (iv) sequences, where incompleteness is dominated by STAI.

\FloatBarrier
\subsection*{Simulation of tapered Gutenberg-Richter magnitudes}

Magnitudes were drawn from the TGR of Eq.~\eqref{eq:main3} with the algorithm of Kagan~\cite{Kagan2002}, which exploits a factorization of the distribution. Let \(M_{gen}\) be the generation threshold, that is, the lowest magnitude that is generated, \(x = M - M_{gen}\) the number of magnitude units above it, and \(\beta = bln(10)\). Eq.~\eqref{eq:main3} keeps the same form if the completeness magnitude \(M_{c}\) is replaced by any other reference magnitude, here \(M_{gen}\). The survival function above \(M_{gen}\), that is, the probability that a magnitude exceeds \(M_{gen} + x\), is then the product of two terms,

\begin{equation}
\label{eq:supp7}
S(x) = S1(x)S2(x)
\end{equation}

where \(S1(x) = \exp( - \beta x)\) is the survival function of the Gutenberg-Richter law and \(S2(x) = \exp\left\lbrack - \frac{10^{1.5x} - 1}{10^{1.5(M_{x} - M_{gen})}} \right\rbrack\) is the survival function of a law in which the excess of seismic moment above that of \(M_{gen}\) is exponentially distributed, with mean equal to the corner moment. Here \(10^{1.5x}\) is the ratio between the seismic moments of magnitudes \(M_{gen} + x\) and \(M_{gen}\).

Consider two independent random magnitudes \(m_{1}\) and \(m_{2}\), with survival functions S1 and S2. The smaller of the two exceeds \(M_{gen} + x\) only if both do, which happens with probability \(S1(x)S2(x)\). The smaller of the two is therefore distributed according to Eq.~\eqref{eq:supp7}. A TGR magnitude \(M\) is generated by drawing \(m_{1}\) from the Gutenberg-Richter law and \(m_{2}\) from the law in which the excess of seismic moment is exponentially distributed and keeping the smaller one. Both draws are obtained by inverting the corresponding survival function at a uniform random number. With \(u_{1}\) and \(u_{2}\) independent and uniform in (0,1),

\begin{equation}
\label{eq:supp8}
m_{1} = M_{gen} - \frac{\ln\left( u_{1} \right)}{\beta}
\end{equation}

\begin{equation}
\label{eq:supp9}
m_{2} = M_{gen} + \frac{2}{3}\log_{10}{\lbrack 1 - 10^{1.5\left( M_{x} - M_{gen} \right)}\ln\left( u_{2} \right)\rbrack}
\end{equation}

\begin{equation}
\label{eq:supp10}
M = \min\left( m_{1},m_{2} \right)
\end{equation}

The procedure requires no rejection step, that is, no generated magnitude is discarded. No maximum magnitude is imposed, and the largest events are limited only by the taper. Binned magnitudes were obtained by rounding the continuous ones to the nearest 0.1.

\FloatBarrier
\subsection*{Unclustered catalogues: asymptotic bias}

We first considered the simplest case, in which the taper is the only departure from the Gutenberg-Richter law. For each of ten corner magnitudes, from 2.5 to 7.0 in steps of 0.5, we generated a catalogue of \(10^{7}\) magnitudes, with b = 1.0 and \(M_{\min}\) = 2.0. The corner therefore lies between 0.5 and 5.0 magnitude units above \(M_{\min}\). This range goes from a taper that shapes the whole FMD above \(M_{\min}\) to one that involves only a negligible fraction of the events. The events are independent, so there is no clustering, and the catalogue is complete above \(M_{\min}\).

Magnitudes are generated above the generation threshold \(M_{gen} =  M_{\min} -  0.05 =  1.95\). After rounding to 0.1, the first bin is centred on \(M_{\min}\) = 2.0 and collects all the magnitudes between 1.95 and 2.05; starting the generation at \(M_{gen}\) ensures that this bin is not truncated, so that the binned catalogue is complete from \(M_{\min}\). The same threshold is used for continuous magnitudes, so that continuous and binned catalogues follow the same distribution. With \(10^{7}\) events the sampling uncertainty is negligible (about \(\frac{b}{\sqrt{N}}\) \ensuremath{\approx} \(3 \times 10^{- 4}\) for the Aki-Utsu estimator), so any deviation of an estimate from b = 1 is a bias caused by the taper. For the Aki-Utsu estimator this bias can be compared with the asymptotic value predicted by Eq.~\eqref{eq:main5}. For the largest corner magnitudes all estimators should return b = 1 within their sampling uncertainty.

\FloatBarrier
\subsection*{Unclustered catalogues: effect of catalogue size}

The bias measured in the first setting is the asymptotic one, that is, the bias in the limit of a very large catalogue. A finite catalogue feels the taper only if it contains events in the magnitude range where the taper acts, and the number of such events grows with the catalogue size \(N\). For b = 1, the fraction of events within one magnitude unit of the corner, or above it, is about \(10^{- \left( M_{x} -  M_{\min} -  1 \right)}\). For \(M_{x}\) = 4.5 and \(M_{\min}\) = 2.0 this is about 3\% of the catalogue, that is, about 10 events in a catalogue of 300 and about \(3 \times 10^{5}\) in a catalogue of \(10^{7}\). In the first case the taper is practically invisible, and in the second it is sampled in detail. We therefore generated unclustered catalogues with sizes \(N\) between \(3 \times 10^{2}\) and \(10^{7}\) events for two corner magnitudes, \(M_{x}\) = 4.0 and 4.5. The b-value, \(M_{\min}\) and the generation threshold \(M_{gen}\) are the same as before. The aim is to establish how the bias builds up with catalogue size, from which size it exceeds the sampling uncertainty of the estimators, and whether the joint estimate of b and \(M_{x}\) can identify the corner magnitude in catalogues of realistic size.

\FloatBarrier
\subsection*{Clustered catalogues with static and short-term incompleteness}

Real catalogues are clustered and incomplete, and magnitude-difference estimators were designed precisely to mitigate these effects~\cite{vanderElst2021,LippielloPetrillo2024}. We therefore tested whether the bias due to the taper persists, is amplified or is reduced under such conditions.

We simulated ETAS catalogues~\cite{Ogata1988} with the forward-branching algorithm of Biondini et al.~\cite{BiondiniEtAl2026} (Appendix B), drawing magnitudes from the TGR. In the ETAS model every event, background or triggered, can trigger its own aftershocks, so that each background event starts a multi-generational cascade. Background events occur as a homogeneous Poisson process at 200 events/day above \(M_{gen}\). The times of the direct aftershocks of an event follow the modified Omori-Utsu law, with exponent \(p\) = 1.1 and time offset \(c\) = 0.01 days, and their number depends exponentially on the magnitude of the triggering event, with productivity exponent \(\alpha =  1.23\beta\), where \(\beta =  b\ln 10\).

Because \(\alpha >  \beta\), the average of the productivity law over an untapered Gutenberg-Richter population diverges, whereas for the TGR it is finite and depends on \(M_{x}\). To keep the branching structure the same for all corner magnitudes, we calibrated the productivity constant \(K\) for each \(M_{x}\) so that the asymptotic branching ratio (the average number of direct aftershocks per event) is 0.8. The calibration uses the mean productivity of the tapered magnitude distribution.

We repeated the simulations for three reference magnitudes, 1.0, 2.0 and 3.0, which are the lowest magnitude \(M_{\min}\) of the complete catalogues and the nominal magnitude of 50\% detection \(M_{c}\) of the incomplete catalogues (defined below). For each of them, the corner magnitude \(M_{x}\) ranged from 1.0 to 3.0 magnitude units above it, in steps of 0.5, and the catalogue size \(N\) from \(3 \times 10^{2}\) to \(10^{7}\) events. For each combination of these parameters, we generated two catalogues: a complete one, and an incomplete one obtained by simulating the detection process.

As for the unclustered catalogues, the complete catalogue has lowest magnitude \(M_{\min}\) and contains all the events above \(M_{gen} =  M_{\min} -  0.05\), and \(N\) is the number of these events. In the incomplete catalogue each event is detected with a probability that depends on its magnitude and on the time elapsed since the preceding large earthquakes, following Biondini et al.~\cite{BiondiniEtAl2026} (Appendix E). Two effects are combined. The first is the static incompleteness of the network (SNDI), which does not change in time. An event of magnitude \(M\) is detected with probability \(\Phi\left\lbrack \frac{M -  \mu}{\sigma} \right\rbrack\), where \(\Phi\) is the standard normal cumulative distribution function, \(\mu =  M_{c} -  0.05\) is the magnitude detected with 50\% probability (the same value as the generation threshold \(M_{gen}\) of the complete catalogue), and \(\sigma\) = 0.25 sets the width of the transition from non-detection to detection. The nominal magnitude of 50\% detection \(M_{c}\) is thus the parameter that sets the position of the static detection function, whose actual 50\% point lies 0.05 below it.

The second effect is the short-term aftershock incompleteness (STAI): after a large earthquake, the smaller events that follow are partly missed. Following Helmstetter et al.~\cite{HelmstetterEtAl2006}, at time \(t\) the 50\% detection magnitude due to the earlier earthquakes is

\begin{equation}
\label{eq:supp11}
\mu(t) =  \max_{i} \left\lbrack m_{i} -  G -  H \log_{10}\left( t -  t_{i} \right) \right\rbrack,
\end{equation}

where \(t\) is in days and the maximum is taken over all earlier events, of magnitude \(m_{i}\) and occurrence time \(t_{i}\), including those that were not detected. The parameter \(G\) = 4.5 is the gap between the magnitude of an event and the 50\% detection magnitude one day after it, and \(H\) = 0.75 is how much this detection magnitude decreases for each tenfold increase of the time elapsed. An event of magnitude \(M\) occurring at time \(t\) is then detected with the smaller of the two probabilities, the static one and the one due to STAI,

\begin{equation}
\label{eq:supp12}
P(M, t) = \min\left\{ \Phi\left\lbrack \frac{M -  \mu}{\sigma} \right\rbrack, \Phi\left\lbrack \frac{M -  \mu(t)}{\sigma} \right\rbrack \right\},
\end{equation}

with \(\sigma\) = 0.25 in both terms. In other words, the 50\% detection magnitude at time \(t\) is the larger of \(\mu\) and \(\mu(t)\): soon after a large earthquake the detection is controlled by STAI, and later by the static incompleteness.

Because detection is probabilistic, events below \(\mu\) can still be detected. The simulation of the incomplete catalogue therefore starts at \(\mu -  4\sigma =  M_{c} -  1.05\), below which the detection probability is lower than \(3.2 \times 10^{- 5}\). This lowers the generation threshold by one magnitude unit with respect to the complete catalogue, from \(M_{gen} =  M_{c} -  0.05\) to \(M_{c} -  1.05\). To keep the same rate of events above \(M_{c} -  0.05\) as in the complete catalogue, the background rate is multiplied by 10, and the ETAS parameter \(K\) is recalibrated so that the branching ratio is 0.8 also in this case.

The complete and incomplete catalogues come from independent simulations: the incomplete catalogue is not obtained by removing events from the complete one. Both contain the same number \(N\) of events, counted after detection in the incomplete case, so that the comparison isolates the effect of incompleteness from that of catalogue size.

\FloatBarrier
\subsection*{Mainshock-aftershock sequences}

To test the case in which incompleteness is dominated by STAI, we simulated single sequences initiated by an imposed mainshock at \(t =  0\), without background, since in the first days the rate is dominated by triggered events. Unlike the previous setting, only incomplete catalogues are considered here, with detection modelled as described above and the nominal magnitude of 50\% detection \(M_{c} =  1.0\), which sets the static 50\% detection magnitude at \(M_{c} -  0.05 =  0.95\). The detection threshold is therefore controlled mainly by STAI and not by the static incompleteness. Aftershock magnitudes follow the TGR with corner magnitudes between two units below and two units above the mainshock magnitude \(M_{main}\), in steps of 0.5. We considered mainshock magnitudes from 4 to 7 in unit steps. Sequences in which an aftershock exceeds the mainshock were excluded, so that the imposed event is always the largest. For \(M_{main} =  4\) only corner magnitudes up to \(M_{main} -  0.5\) were considered, because for higher corners almost no sequence satisfies this condition.

The analysis window is the first 3 days of the sequence, when STAI is strongest. Each catalogue contains exactly \(N =  10^{4}\) detected aftershocks, with the mainshock excluded from the count and from the estimates. The same \(N\), window and detection model are used for all combinations of \(M_{main}\) and \(M_{x}\), so that differences among them reflect the mainshock magnitude and the corner magnitude and not the sample size.

\FloatBarrier
\subsection*{b-value estimators}

We estimated the b-value with five estimators, applied both to continuous magnitudes and to magnitudes binned at \(\Delta M\) = 0.1, the bin width. The first is the Aki-Utsu estimator, \(b = \frac{\log_{10}(e)}{\left\langle M \right\rangle -  M_{t}}\), where \(\left\langle M \right\rangle\) is the mean magnitude of the catalogue and \(M_{t}\) the threshold magnitude above which it is analysed; this is Eq.~\eqref{eq:main4} with \(M_{c}\) replaced by \(M_{t}\). For binned magnitudes the threshold is the lower edge of the first bin, \(M_{t} =  m_{\min} - \frac{\Delta M}{2}\) (half-bin correction;~\cite{Utsu1965,Bender1983}), where \(m_{\min}\) is the smallest magnitude of the catalogue (\(M_{t} = M_{gen}\) for complete catalogues). For continuous magnitudes no correction is needed and \(M_{t} =  m_{\min}\)~\cite{Aki1965}.

The second is b-positive, which uses the differences \(d\) between the magnitudes of consecutive events (each magnitude minus the previous one) that are at least \(\Delta M_{\min}\) = 0.1~\cite{vanderElst2021}.

The third is b-more-positive~\cite{LippielloPetrillo2024}, a generalization of b-positive. Instead of using only consecutive events, each event is paired with the first subsequent event whose magnitude is not smaller than its own, searched among the following \(l = 10\) events and within 1 day. As in b-positive, the resulting difference is retained only if it is at least \(\Delta M_{\min}\) = 0.1.

We call b-positive and b-more-positive magnitude-difference estimators. For both, the b-value is computed from the mean \(\left\langle d \right\rangle\) of the retained differences, because under the Gutenberg-Richter law the excess of these differences over \(\Delta M_{\min}\) depends only on b (it is exponentially distributed, with mean \(\frac{1}{b\ln 10}\), for continuous magnitudes). For binned magnitudes, whose differences are multiples of \(\Delta M\), we used the expression of Tinti \& Gasperini~\cite{TintiGasperini2024},

\begin{equation}
\label{eq:supp13}
b =  \frac{1}{2\delta \ln 10}\ln\left( \frac{\langle d\rangle -  \Delta M_{\min} +  2\delta}{\langle d\rangle -  \Delta M_{\min}} \right),
\end{equation}

where \(\delta = \frac{\Delta M}{2}\) is half the bin width. For continuous magnitudes we used the expression of Lippiello \& Petrillo~\cite{LippielloPetrillo2024},

\begin{equation}
\label{eq:supp14}
b =  \frac{1}{\ln 10\left( \langle d\rangle -  \Delta M_{\min} \right)}.
\end{equation}

The first three estimators assume an untapered Gutenberg-Richter law, that is, without a corner magnitude, whereas the fourth and fifth account for the taper.

The fourth estimator, b-tapered, fits the tapered law by maximum likelihood~\cite{KaganSchoenberg2001,Kagan2002}, estimating b and \(M_{x}\) together, so as to separate a change in slope from a change in corner magnitude. For each pair of \(b\) and \(M_{x}\), Eq.~\eqref{eq:main3}, with \(M_{c}\) replaced by the threshold \(M_{t}\), gives the survival probability \(S(x)\) of exceeding \(M_{t} \) by at least \(x\). A bin with lower and upper magnitude edges \(L_{j}\) and \(U_{j}\) returns a probability

\begin{equation}
\label{eq:supp15}
p_{j} =  S\left( L_{j} -  M_{t} \right) -  S\left( U_{j} -  M_{t} \right).
\end{equation}

If \(n_{j}\) earthquakes belong to the bin \(j\), the log-likelihood of the catalogue, which measures how probable the observed magnitudes are for a given pair \(b\) and \(M_{x}\), is

\begin{equation}
\label{eq:supp16}
LL\left( b, M_{x} \right) =  \sum_{j}{n_{j} \ln  p_{j}}.
\end{equation}

We maximized Eq.~\eqref{eq:supp16} with a constrained optimization~\cite{NelderMead1965}, in which \(b\) cannot be lower than 0.075.

For continuous magnitudes the likelihood is built on the probability density of the magnitudes instead of the bin probabilities. Since \(S(x)\), given by Eq.~\eqref{eq:main3}, is the fraction of events that exceed a magnitude \(x\) units above the threshold, the density is its negative derivative, \(f(m) =  - \frac{dS\left( m -  M_{t} \right)}{dm}\), where the threshold \(M_{t}\) is the smallest magnitude of the catalogue. The log-likelihood is the sum of \(\ln{f\left( m_{i} \right)}\) over all events \(i\), with no binning.

The fifth estimator, b-tapered incomplete, accounts simultaneously for the taper and for the incompleteness of the smallest magnitudes and was applied only to the clustered catalogues and to the aftershock sequences. The TGR density \(f(m)\) is multiplied by the probability \(q(m)\) that an event of magnitude \(m\) is detected. As in the simulated detection process, \(q(m)\) is a cumulative Gaussian with 50\% detection magnitude \(\mu\) and standard deviation \(\sigma\)~\cite{OgataKatsura1993}, but here \(\mu\) and \(\sigma\) are unknown and are estimated from the catalogue:

\begin{equation}
\label{eq:supp17}
q(m) =  \Phi\left\lbrack \frac{m -  \mu}{\sigma} \right\rbrack,
\end{equation}

where \(\Phi\) is defined as above. This detection function is static: it describes the static incompleteness of the network (SNDI) but not the time-dependent STAI. The probability that a detected event falls in bin \(j\) is then

\begin{equation}
\label{eq:supp18}
p_{j} =  \frac{\int_{L_{j}}^{U_{j}}{q(m) f(m) dm}}{\sum_{k}{\int_{L_{k}}^{U_{k}}{q(m) f(m) dm}}},
\end{equation}

which replaces Eq.~\eqref{eq:supp15} in the likelihood of Eq.~\eqref{eq:supp16}: the numerator is the probability that an event falls in bin \(j\) and is detected, and the denominator, which sums over all bins, is the probability that an event is detected, so that the probabilities \(p_{j}\) add up to one. For continuous magnitudes, Eq.~\eqref{eq:supp18} is replaced by the density of the detected magnitudes, \(\frac{q(m)f(m)}{}\int_{}{q(m)f(m)dm}\), and the log-likelihood is the sum of its logarithm over the events. The four parameters \(b\), \(M_{x}\), \(\mu\) and \(\sigma\) are estimated jointly, with the integrals evaluated numerically, and uncertainties were obtained from 1000 bootstrap resamples of each catalogue, that is, from 1000 catalogues of the same size drawn at random, with replacement, from the original one.

Estimates were computed only for catalogues of at least 50 events above the cutoff, that is, the lowest magnitude included in the analysis. The cutoff of complete catalogues, both unclustered and clustered, is \(M_{\min}\), so that they are analysed entirely, while the incomplete ones are analysed without cutoff, so that no estimate of the completeness magnitude is needed. For mainshock-aftershock sequences the incomplete catalogues are analysed both as generated and above the maximum-curvature magnitude \(M_{c}^{maxc}\)~\cite{WiemerWyss2000}, the magnitude at which the non-cumulative frequency-magnitude distribution has its maximum, a common estimate of the completeness magnitude.

\begin{figure}[!htbp]
  \centering
  \includegraphics[width=\linewidth,height=0.70\textheight,keepaspectratio]{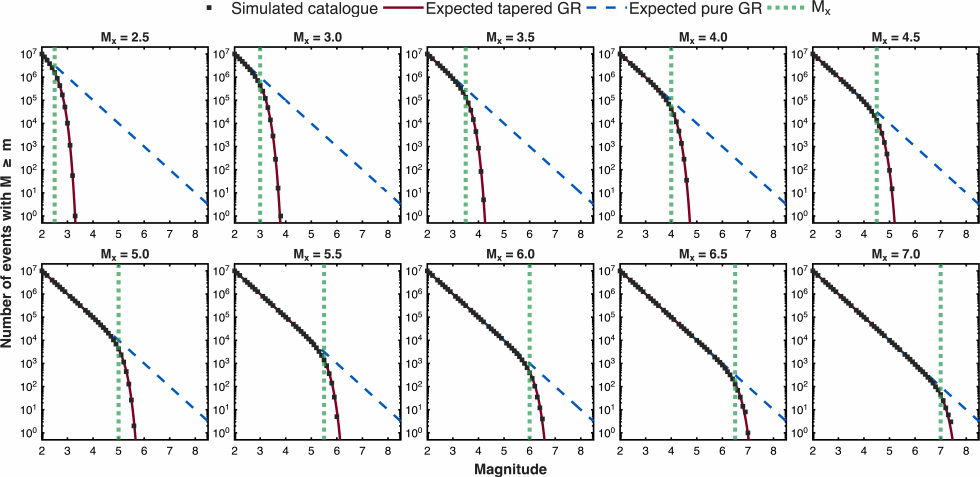}
  \caption[]{\textbf{Same as Fig.~\ref{fig:2} for magnitudes binned at 0.1.} Frequency-magnitude distributions of simulated unclustered catalogues of 10\textsuperscript{7} magnitudes, rounded to 0.1, for corner magnitudes from 2.5 (top left) to 7.0 (bottom right) in steps of 0.5. Squares give the number of events with magnitude greater than or equal to the lower edge of each bin. The solid red curve, the dashed blue line and the dotted green line are as in Fig.~\ref{fig:2}.}
  \label{fig:S1}
\end{figure}

\begin{figure}[!htbp]
  \centering
  \includegraphics[width=0.84\linewidth,height=0.70\textheight,keepaspectratio]{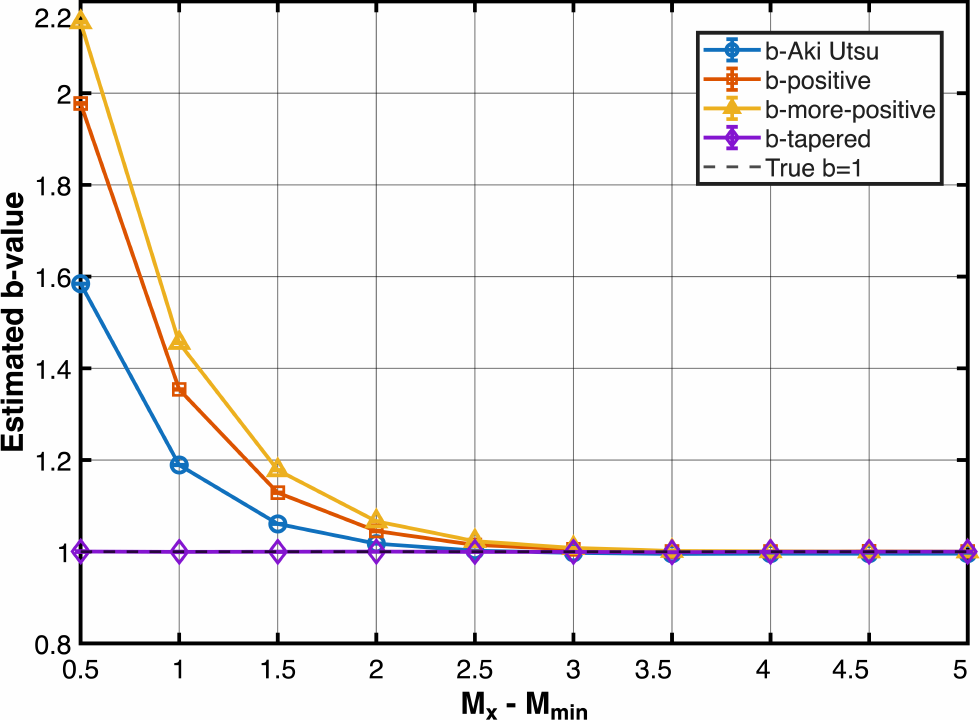}
  \caption[]{\textbf{Same as Fig.~\ref{fig:3} for magnitudes binned at 0.1.} Estimated b-value as a function of \(M_{x} -  M_{\min}\) for the catalogues of Fig.~\ref{fig:S1}, obtained with the Aki-Utsu, b-positive, b-more-positive and b-tapered estimators. Error bars give the 1\ensuremath{\sigma} uncertainty, and the dashed line marks the true b-value = 1.0.}
  \label{fig:S2}
\end{figure}

\begin{figure}[!htbp]
  \centering
  \includegraphics[width=0.84\linewidth,height=0.70\textheight,keepaspectratio]{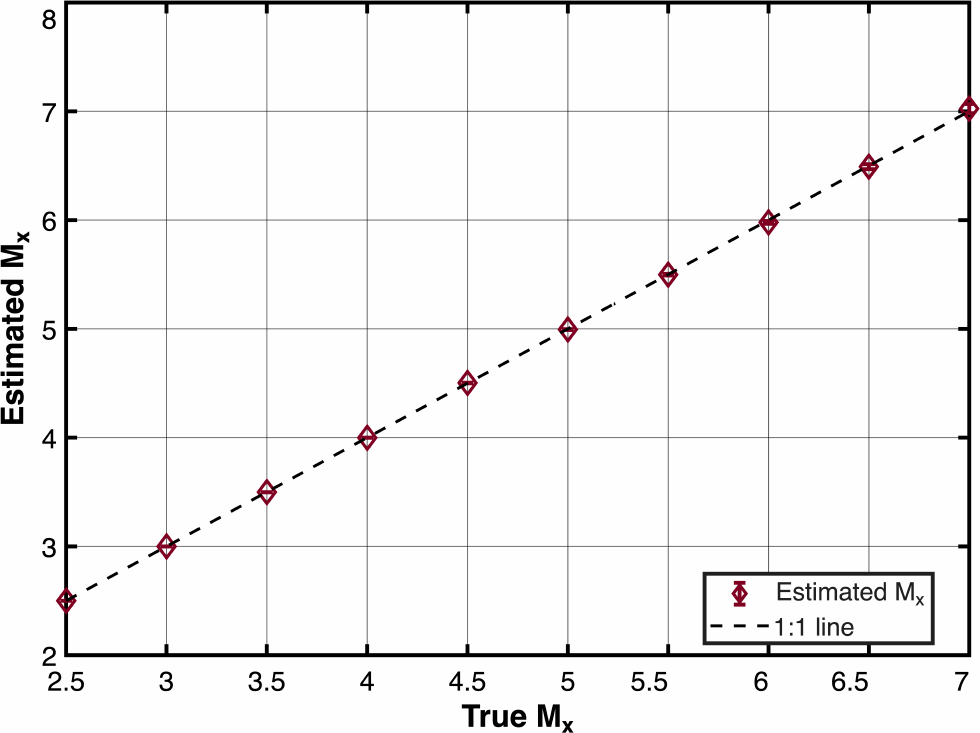}
  \caption[]{\textbf{Same as Fig.~\ref{fig:4} for magnitudes binned at 0.1.} Corner magnitude estimated with the b-tapered estimator as a function of the true corner magnitude, for the catalogues of Fig.~\ref{fig:S1}. Markers give the estimates of \(M_{x}\), with error bars showing the 1\ensuremath{\sigma} uncertainty, and the dashed line is the 1:1 line.}
  \label{fig:S3}
\end{figure}

\begin{figure}[!htbp]
  \centering
  \includegraphics[width=\linewidth,height=0.70\textheight,keepaspectratio]{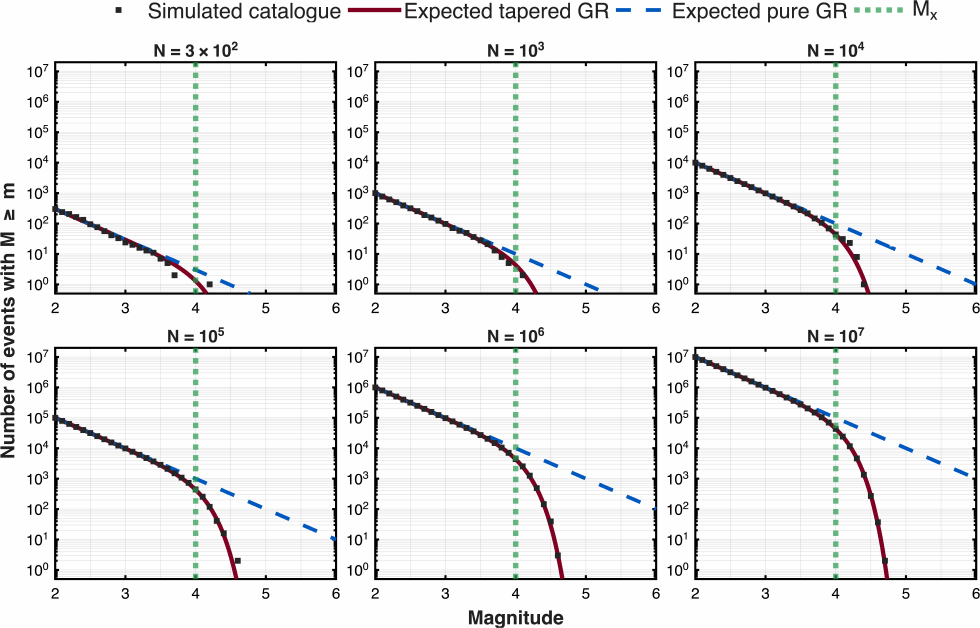}
  \caption[]{\textbf{Same as Fig.~\ref{fig:5} for magnitudes binned at 0.1.} Frequency-magnitude distributions of unclustered catalogues of increasing size (N in the title, from 300 to 10\textsuperscript{7}), for a corner magnitude of 4.0, with b = 1.0 and \(M_{\min}\) = 2.0. Symbols and lines as in Fig.~\ref{fig:S1}; the dotted green vertical line marks the corner magnitude \(M_{x}\).}
  \label{fig:S4}
\end{figure}

\begin{figure}[!htbp]
  \centering
  \includegraphics[width=0.84\linewidth,height=0.70\textheight,keepaspectratio]{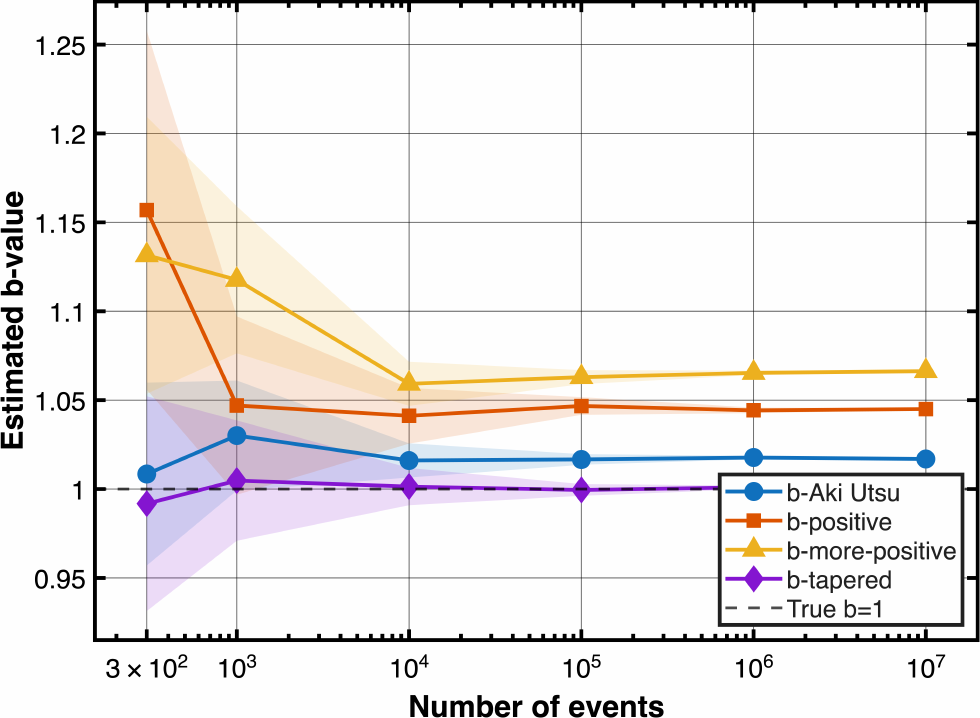}
  \caption[]{\textbf{Same as Fig.~\ref{fig:6} for magnitudes binned at 0.1.} Estimated b-value as a function of catalogue size (logarithmic axis) for the catalogues of Fig.~\ref{fig:S4}. Estimators and error bars as in Fig.~\ref{fig:S2}; the dashed line marks the true b-value = 1.0.}
  \label{fig:S5}
\end{figure}

\begin{figure}[!htbp]
  \centering
  \includegraphics[width=0.84\linewidth,height=0.70\textheight,keepaspectratio]{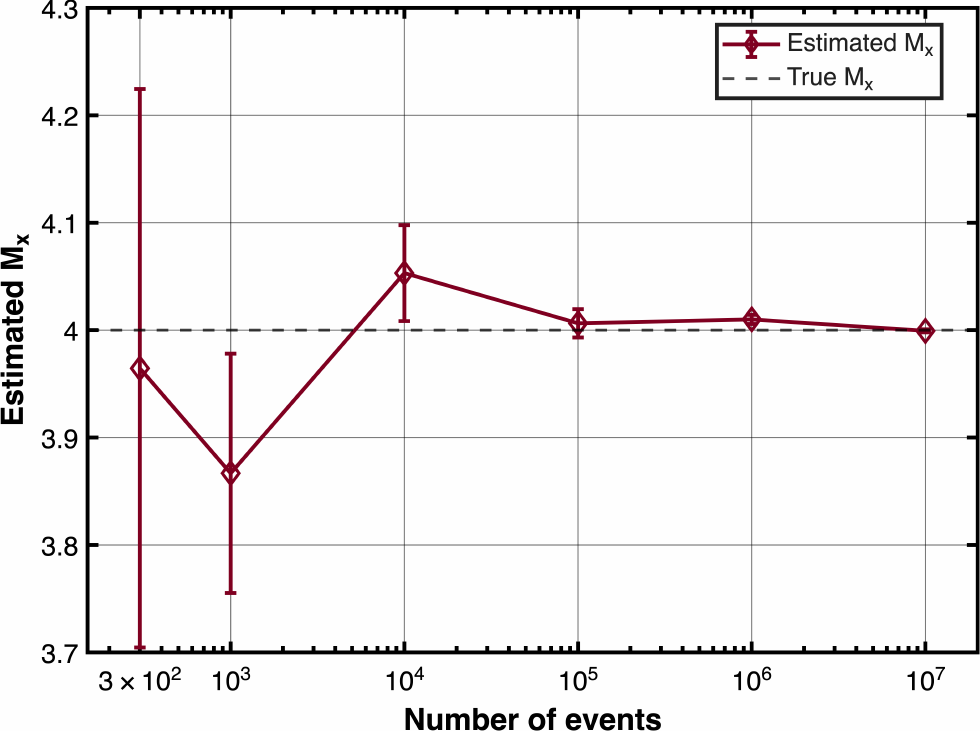}
  \caption[]{\textbf{Same as Fig.~\ref{fig:7} for magnitudes binned at 0.1.} Corner magnitude estimated with the b-tapered estimator as a function of catalogue size for the catalogues of Fig.~\ref{fig:S4} (true corner magnitude 4.0). Markers give the estimates of \(M_{x}\), with error bars showing the 1\ensuremath{\sigma} uncertainty, and the dashed line marks the true corner magnitude.}
  \label{fig:S6}
\end{figure}

\begin{figure}[!htbp]
  \centering
  \includegraphics[width=\linewidth,height=0.70\textheight,keepaspectratio]{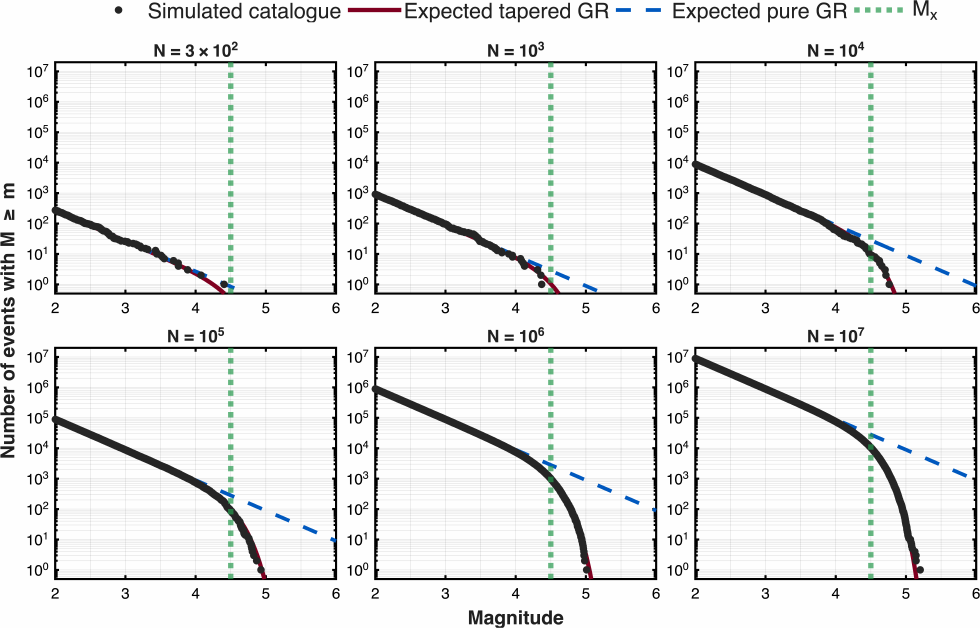}
  \caption[]{\textbf{Same as Fig.~\ref{fig:5} for a corner magnitude of 4.5.} Frequency-magnitude distributions of simulated unclustered catalogues of increasing size, with continuous magnitudes, b = 1.0 and \(M_{\min}\) = 2.0. Each panel shows a catalogue with the number of events N indicated in the title, from 300 to 10\textsuperscript{7}. Symbols and lines as in Fig.~\ref{fig:2}; the dotted green vertical line marks the corner magnitude \(M_{x}\) = 4.5.}
  \label{fig:S7}
\end{figure}

\begin{figure}[!htbp]
  \centering
  \includegraphics[width=0.84\linewidth,height=0.70\textheight,keepaspectratio]{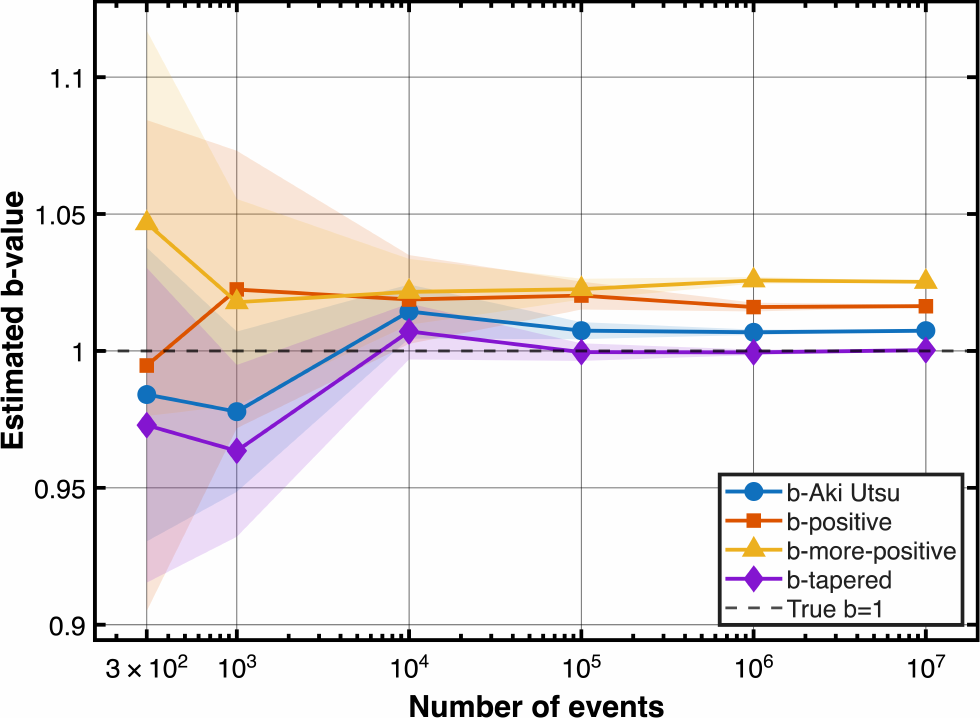}
  \caption[]{\textbf{Same as Fig.~\ref{fig:6} for a corner magnitude of 4.5.} Estimated b-value as a function of catalogue size, obtained for the catalogues of Fig.~\ref{fig:S7} with the Aki-Utsu, b-positive, b-more-positive and b-tapered estimators. Error bars give the 1\ensuremath{\sigma} uncertainty, the dashed line marks the true b-value = 1.0 and the horizontal axis is logarithmic.}
  \label{fig:S8}
\end{figure}

\begin{figure}[!htbp]
  \centering
  \includegraphics[width=0.84\linewidth,height=0.70\textheight,keepaspectratio]{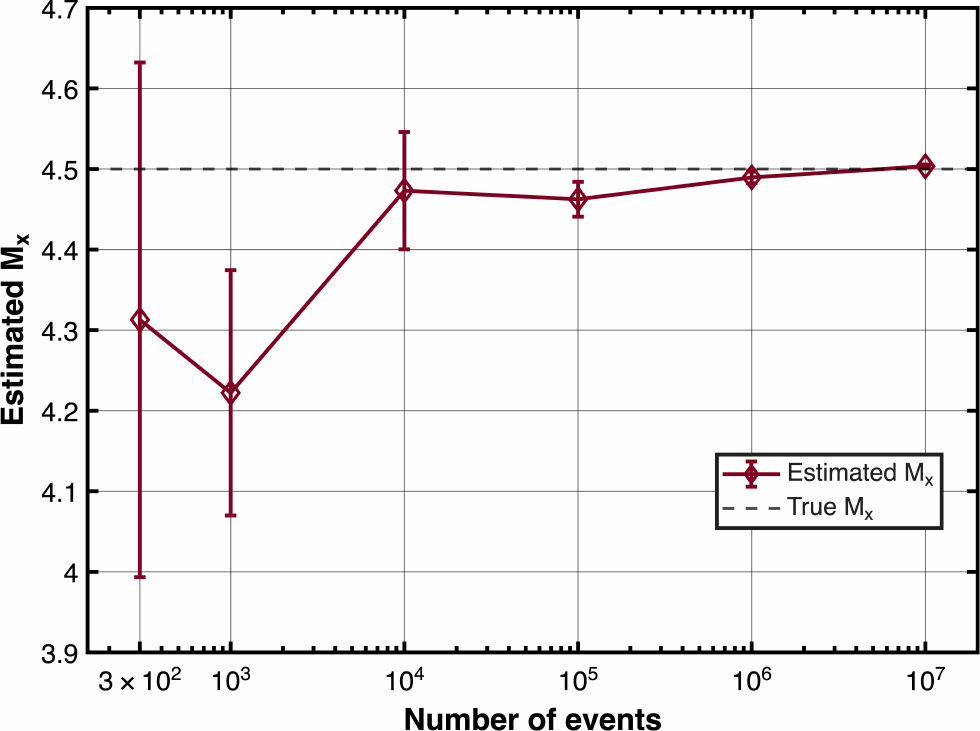}
  \caption[]{\textbf{Same as Fig.~\ref{fig:7} for a corner magnitude of 4.5.} Corner magnitude estimated with the b-tapered estimator as a function of catalogue size, for the catalogues of Fig.~\ref{fig:S7}. Markers give the estimates of \(M_{x}\), with error bars showing the 1\ensuremath{\sigma} uncertainty, and the dashed line marks the true corner magnitude.}
  \label{fig:S9}
\end{figure}

\begin{figure}[!htbp]
  \centering
  \includegraphics[width=\linewidth,height=0.70\textheight,keepaspectratio]{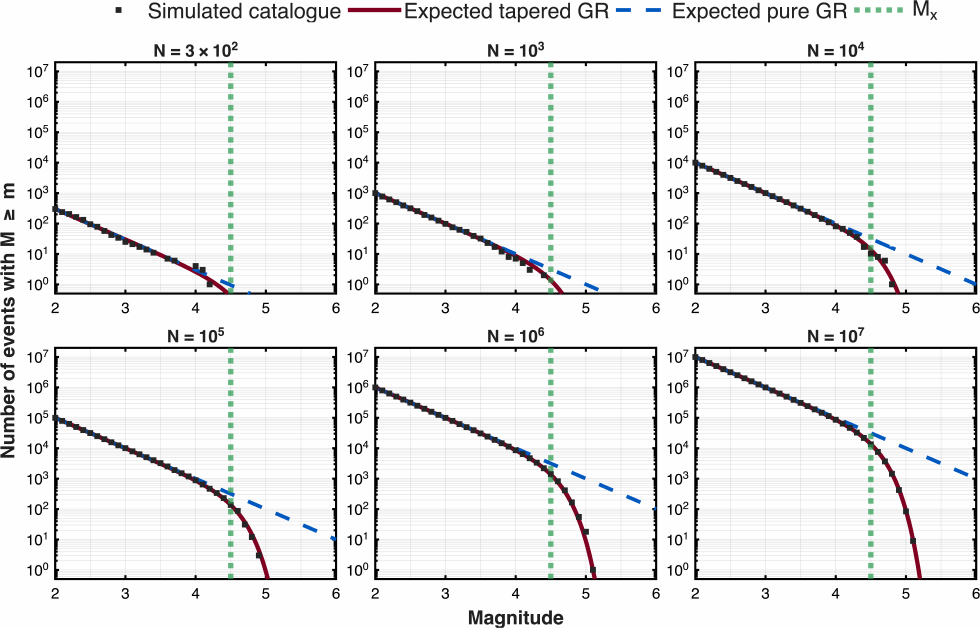}
  \caption[]{\textbf{Same as Fig.~\ref{fig:S7} for magnitudes binned at 0.1.} Frequency-magnitude distributions of unclustered catalogues of increasing size, for a corner magnitude of 4.5. Symbols and lines as in Fig.~\ref{fig:S4}.}
  \label{fig:S10}
\end{figure}

\begin{figure}[!htbp]
  \centering
  \includegraphics[width=0.84\linewidth,height=0.70\textheight,keepaspectratio]{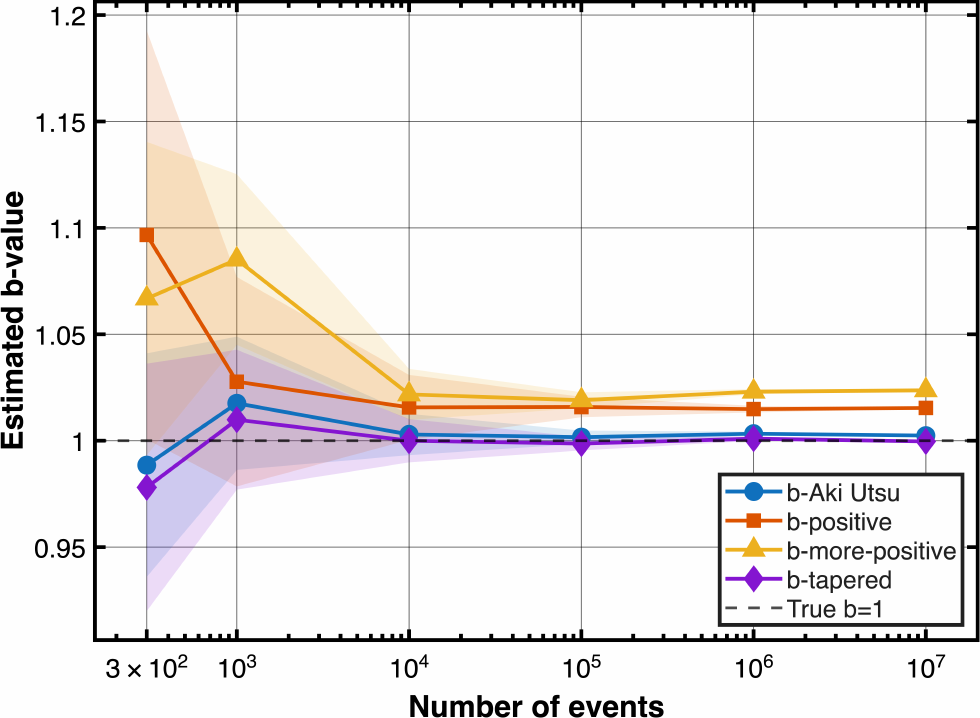}
  \caption[]{\textbf{Same as Fig.~\ref{fig:S8} for magnitudes binned at 0.1.} Estimated b-value as a function of catalogue size for the catalogues of Fig.~\ref{fig:S10}. Estimators and error bars as in Fig.~\ref{fig:S2}; the dashed line marks the true b-value = 1.0.}
  \label{fig:S11}
\end{figure}

\begin{figure}[!htbp]
  \centering
  \includegraphics[width=0.84\linewidth,height=0.70\textheight,keepaspectratio]{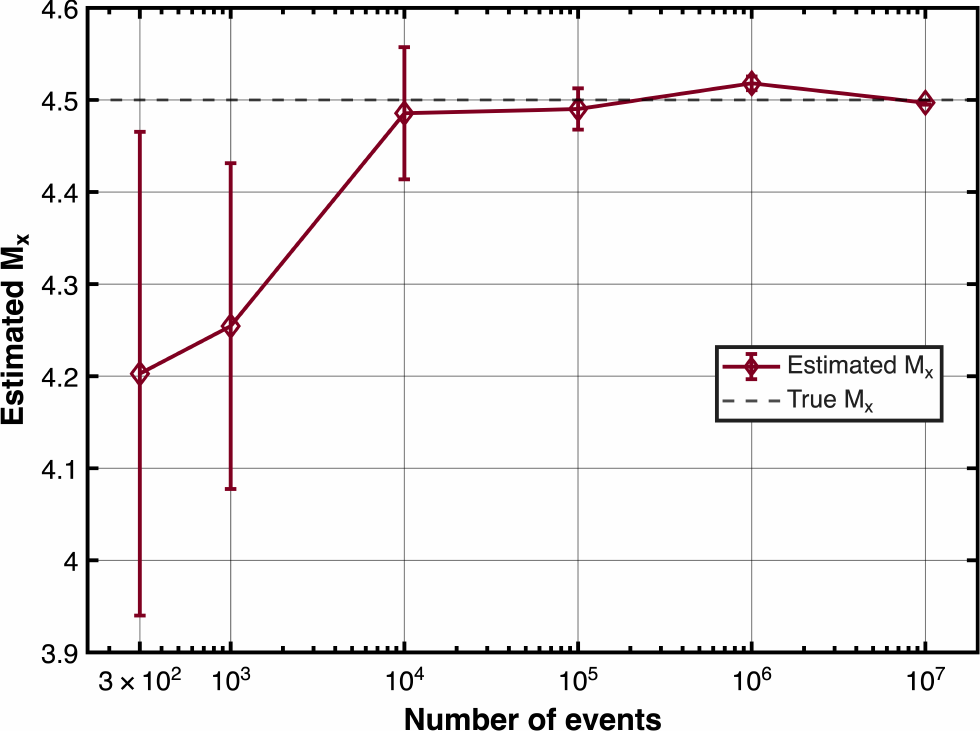}
  \caption[]{\textbf{Same as Fig.~\ref{fig:S9} for magnitudes binned at 0.1.} Corner magnitude estimated with the b-tapered estimator as a function of catalogue size for the catalogues of Fig.~\ref{fig:S10}. Markers, error bars and dashed line as in Fig.~\ref{fig:S6}.}
  \label{fig:S12}
\end{figure}

\begin{figure}[!htbp]
  \centering
  \includegraphics[width=\linewidth,height=0.70\textheight,keepaspectratio]{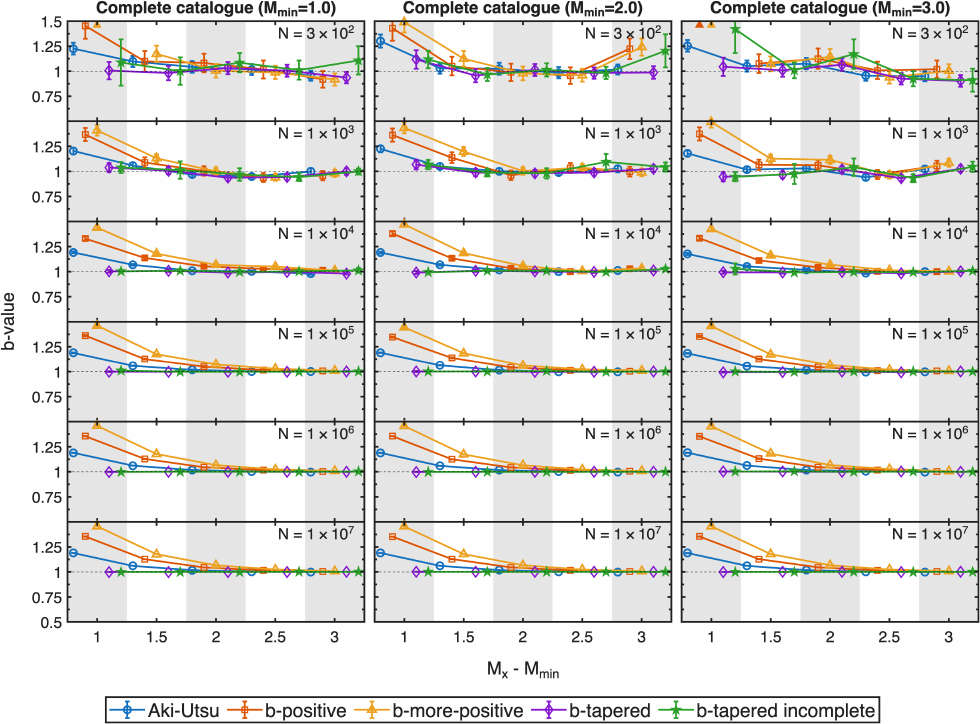}
  \caption[]{\textbf{Same as Fig.~\ref{fig:8} for magnitudes binned at 0.1.} Complete clustered catalogues. Layout, estimators, markers, error bars and symbols as in Fig.~\ref{fig:8}.}
  \label{fig:S13}
\end{figure}

\begin{figure}[!htbp]
  \centering
  \includegraphics[width=\linewidth,height=0.70\textheight,keepaspectratio]{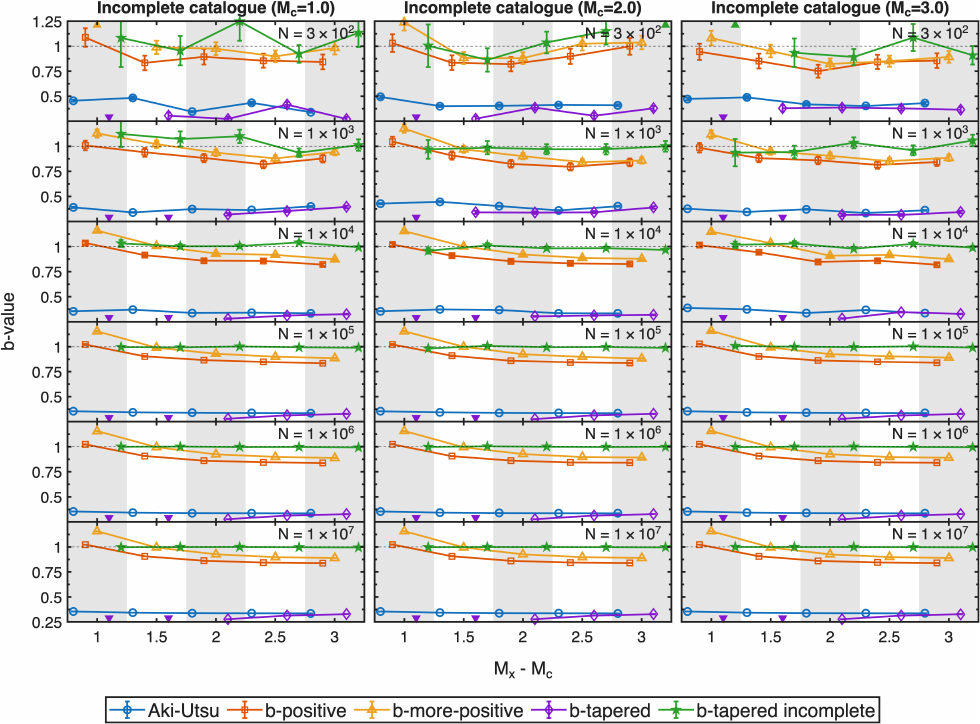}
  \caption[]{\textbf{Same as Fig.~\ref{fig:9} for magnitudes binned at 0.1.} Incomplete clustered catalogues, analysed without cutoff magnitude. Layout, estimators, markers, error bars and symbols as in Fig.~\ref{fig:9}.}
  \label{fig:S14}
\end{figure}

\begin{figure}[!htbp]
  \centering
  \includegraphics[width=\linewidth,height=0.70\textheight,keepaspectratio]{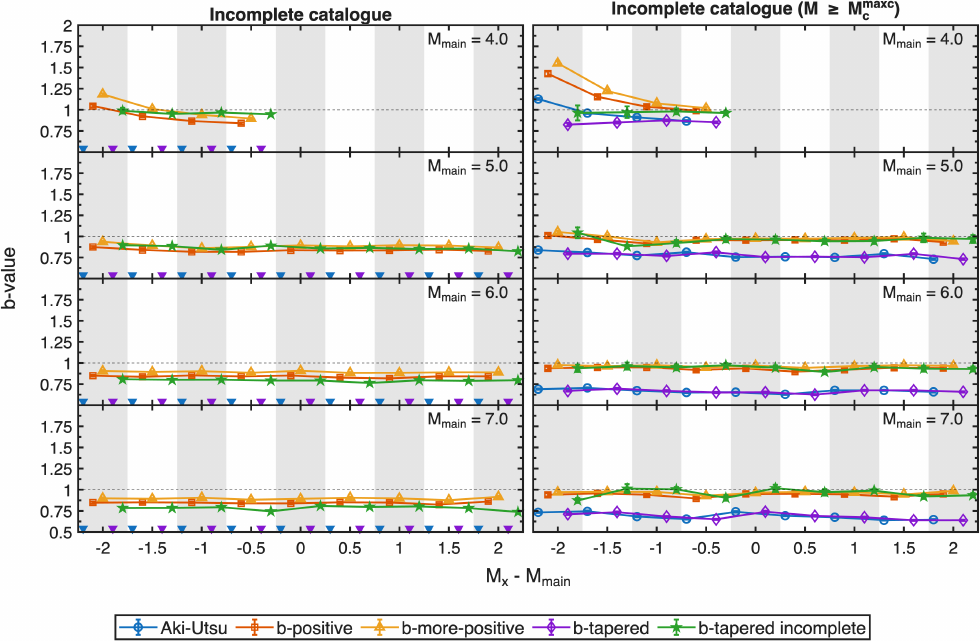}
  \caption[]{\textbf{Same as Fig.~\ref{fig:10} for magnitudes binned at 0.1.} Aftershock sequences, analysed without cutoff magnitude (left) and above the maximum-curvature magnitude (right). Layout, estimators, markers, error bars and symbols as in Fig.~\ref{fig:10}.}
  \label{fig:S15}
\end{figure}

\end{document}